\documentclass[aps,prl,reprint,groupedaddress]{revtex4-2}
\usepackage{amsmath,amssymb}

\usepackage{graphicx}
\usepackage{bm}
\usepackage{xcolor}
\usepackage[hypertexnames=false,colorlinks=true,linkcolor=blue,citecolor=blue,urlcolor=blue]{hyperref}

\newcommand{\VarG}{\mathrm{Var}(\hat G)}
\newcommand{\VarGa}{\mathrm{Var}(\hat G_1)}
\newcommand{\tr}{\operatorname{tr}}
\newcommand{\dd}{\mathrm{d}}
\newcommand{\VarGb}{\mathrm{Var}(\hat G_2)}
\newcommand{\Call}{\mathcal C}

\usepackage{bibunits}
\begin{document}

\title{Precision Limits of Exceptional-Point Sensing under Internal Loss and Gain}

\author{Amer Abdulghani}
\author{Salah Abdo}
\author{Khalil As'ham}
\author{Haroldo T. Hattori}
\author{Andrey E. Miroshnichenko}
\affiliation{School of Engineering and Technology, University of New South Wales at Canberra, Canberra, ACT 2610, Australia}

\date{\today}

\begin{abstract}
Exceptional points (EPs) are widely pursued for sensing because a small perturbation strongly splits their resonances. Whether they improve quantum-noise-limited precision, however, depends on how much information is accessible before it is lost inside the sensor. Here we establish the precision limit of $n$ coupled, phase-preserving resonators whose modes all decay at least at amplitude rate $\delta$. For internal photon loss at rate $\kappa_i<\delta$, passive networks probed with coherent light recover at most a fraction $1-(1-\kappa_i/\delta)^{2n}$ of the information per stored photon allowed by this loss. We show that the optimal network that reaches the limit is an order-$n$ EP for a matched signal--realizable without nonreciprocity by a simple chain of coupled resonators. Adding phase-preserving gain cannot surpass this bound once its amplified noise is accounted for in the fluctuation budget. Across all such networks, the resulting information enhancement over a single resonator approaches $n$-fold at weak loss and vanishes once $\kappa_i$ reaches $\delta$. We further show that, under static fabrication errors, maintaining this minimum decay rate favors a near-EP sensor whose poles are slightly split in advance.
\end{abstract}

\maketitle

\textit{Introduction.}--Light lost inside a resonator carries
away information about its resonance frequency \cite{Miao2019}.
For an internal photon loss rate $\kappa_i$, the quantum Fisher
information (QFI) rate for a frequency shift is bounded by
$4/\kappa_i$ per stored photon \cite{Geng2022,Gorecki2025}.
A critically coupled cavity reaches this limit at an amplitude
decay rate $\kappa_i$. Some measurements require faster decay.
For example, strong overcoupling enables dispersive readout
well within a superconducting qubit's lifetime
\cite{Walter2017}. When the minimum amplitude decay rate
$\delta$ exceeds $\kappa_i$, a single passive cavity must be
overcoupled and falls short of the limit, leaving room for
multimode enhancement.

Exceptional points (EPs) have long been pursued as an
alternative route to high sensitivity. At an EP of order $n$
($\mathrm{EP}_n$), $n$ eigenvalues and their eigenvectors
coalesce
\cite{Kato1966,Heiss2012,ElGanainy2018,Ozdemir2019,Miri2019},
and a generic perturbation of strength $\epsilon$ splits the
resonances as $\epsilon^{1/n}$
\cite{Wiersig2014,Wiersig2016,Liu2016,Wiersig2020PR,
Chen2017,Hodaei2017}.
Mode nonorthogonality can also amplify quantum noise
\cite{Petermann1979,Siegman1989,Pick2017,WangH2020,Wiersig2020NC}.
Accordingly, several studies have argued that enhanced
resonance splitting alone offers no fundamental advantage
in sensing precision
\cite{Langbein2018,Lau2018,Mortensen2018,ChenC2019,Duggan2022,
Ding2023,Anderson2023,Loughlin2024,Zeng2025,Tchodimou2026,
Almanakly2026}.

At equal decay rates, however, passive EPs can outperform
isolated resonances in QFI per incident photon under coherent
illumination~\cite{Wiersig2026}. In the two-ring sensor studied
there, this advantage disappears above a critical internal loss
when only the ring farther from the waveguide shifts. It remains
unclear how much $n$ coupled resonators can outperform the best
single cavity under a common minimum decay rate, which network
and signal profile maximize the advantage, and whether gain can
improve it.

At fixed incident power, phase-preserving gain can enhance the
QFI rate carried by displacements of the monitored
fields~\cite{Zhang2019} while amplifying intracavity fluctuations.
We therefore compare coherently driven sensors at fixed variance
of the intracavity quadrature that couples to the signal
(the linearized signal generator). This variance sets the
frequency-integrated displacement information across all
outputs~\cite{Miao2017,Hupfl2024} and equals the stored photon
number in passive networks when every resonance shifts by
$\pm\theta$.

Here we consider phase-preserving linear networks with uniform
internal loss $\kappa_i$ and a minimum amplitude decay rate
$\delta$ on every pole. For a static signal, the maximum
displacement QFI rate of $n$ modes relative to the best single
cavity is
\begin{equation}
R_n=\frac{1-\rho^{2n}}{1-\rho^2},
\qquad
\rho=\max\!\left(0,\,1-\frac{\kappa_i}{\delta}\right).
\label{eq:introRn}
\end{equation}
Here $\rho^2$ is the optimal single cavity's resonant power
reflectance. For $\kappa_i\geq\delta$, critical coupling gives
$R_n=1$. For $0<\kappa_i<\delta$, $R_n$ increases with $n$
and approaches $n$ in the weak-loss limit.

Remarkably, although we impose no spectral degeneracy,
attaining this optimum for $n\geq2$ in the latter regime
requires all $n$ poles to coalesce at $-\delta$ into an
order-$n$ exceptional point. The optimal network is passive,
with a single effective external channel and a matched signal.
Networks with phase-preserving gain fall strictly below this
optimum.

The advantage arises from longer photon dwell time at
unchanged pole decay rates. In the resonantly driven reciprocal
chain of Fig.~\ref{fig:fraction}(a), alternating shifts of equal
magnitude attain the optimum, whereas a uniform shift can yield
less information than the best single cavity.

\begin{figure*}[t]
\centering
\includegraphics[width=\textwidth]{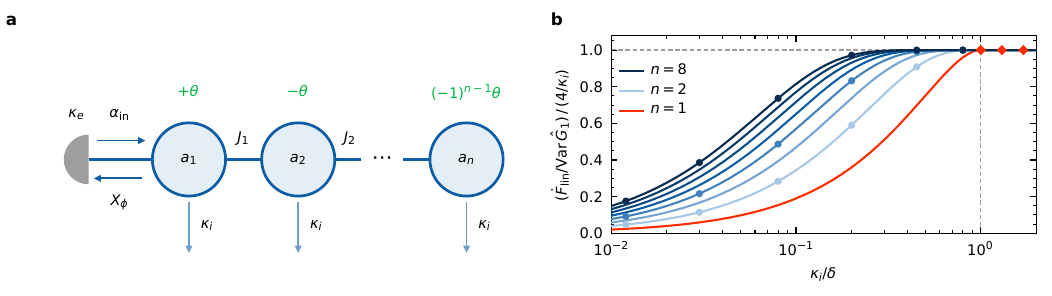}
\caption{Optimal sensing under internal loss.
(a) A single port drives the reciprocal chain and collects
the reflected field for homodyne detection. Resonator $m$
has unmonitored photon loss rate $\kappa_i$ and frequency
shift $(-1)^{m-1}\theta$.
(b) Displacement QFI rate per unit generator variance as a
fraction of $4/\kappa_i$. Solid curves give the bound
$1-\rho^{2n}$ from Eq.~\eqref{eq:lossy} for $n=1$ (red) and $n=2,\ldots,8$
(light to dark blue). Circles show matched chains ($n=2,4,8$).
Diamonds mark a critically coupled cavity, which satisfies
the pole floor only for $\kappa_i\geq\delta$. Gray dashed
lines mark unity and $\kappa_i=\delta$.}
\label{fig:fraction}
\end{figure*}

\textit{Model.}---We consider a phase-preserving linear network
of $n$ coupled bosonic modes $a=(a_1,\ldots,a_n)^{\mathrm T}$.
In the frame rotating at the coherent probe frequency, the
Hamiltonian is $a^\dagger(H+\theta V)a$. Here $H=H^\dagger$
describes the detunings and couplings, and $V=V^\dagger$
specifies the profile of the weak static signal $\theta$.
The modes couple to Markovian external loss and gain ports and
lose photons independently to unmonitored internal baths at
rate $\kappa_i$ per mode. Apart from the probe, all inputs
are in vacuum
\cite{Gardiner1985,GardinerZoller,Clerk2010,Combes2017}.

Partial or inefficient readout cannot increase the accessible
information. We therefore assume ideal monitoring of all
external outputs, including those of the gain ports. We exclude technical
noise, which can alter the observed enhancement
\cite{Kononchuk2022,YangK2026,Assouly2026}. Phase-sensitive
amplification \cite{WangC2026,WangCM2026} and nonlinear EPs
\cite{Yu2026} lie outside this model.

Writing $a=\psi+\delta a$, with $\psi=\langle a\rangle$ the
stationary mean field, we define the normally ordered noise
occupation matrix
$P_{jk}=\langle\delta a_k^\dagger\delta a_j\rangle$.
The quantum Langevin equations give the unperturbed drift
matrix $A$ and the steady-state condition for
$P$~\cite[Sec.~S1]{SM}
\begin{equation}
\begin{aligned}
A&=-iH-\tfrac12(K_L-K_G+\kappa_i\openone),\\
AP+PA^\dagger&=-K_G,
\end{aligned}
\label{eq:model}
\end{equation}
where $K_L,K_G\succeq0$ denote the external loss and gain rate
matrices, respectively. A passive network has $K_G=0$ and hence
$P=0$, whereas gain generates intracavity fluctuations even for
vacuum inputs.

For both the network and the reference cavity, we impose
$\mathrm{Re}\,\lambda_j(A)\leq-\delta<0$ on every eigenvalue
of the drift matrix $A$. This \textit{pole floor} ensures
stability and sets a minimum asymptotic amplitude decay rate
without fixing the group delay or settling
time~\cite[Sec.~S7]{SM}. For a passive cavity with external
coupling rate $\kappa_e$, the condition becomes
$(\kappa_e+\kappa_i)/2\geq\delta$~\cite[Secs.~S1 and S2]{SM}.

The signal generator $\hat G\equiv\partial_\theta\hat H=a^\dagger Va$
is the intracavity observable to which the signal couples.
Its linear part
$\hat G_1=v^\dagger\delta a+\mathrm{h.c.}$, where $v=V\psi$,
displaces the output fields. We denote the displacement
QFI rate of the monitored outputs by $\dot F_{\rm lin}$.
For coherently driven passive networks, this is the full QFI
rate. With gain, the output covariance can also carry
information~\cite[Sec.~S6]{SM}. The variance
$\VarGa=\lVert v\rVert^2+2v^\dagger Pv$ quantifies fluctuations
of the intracavity quadrature defined by $v$, including those
generated by gain. In passive networks, only the vacuum
contribution $\lVert V\psi\rVert^2$ remains, which equal to the
stored photon number when $V^2=\openone$.

By the input--output relations and Parseval's
theorem~\cite[Sec.~S1]{SM}, the displacement QFI spectrum
$f(\omega)$ of all outputs, including gain and internal-loss
ports, satisfies
$\int_{-\infty}^{\infty}f(\omega)\,\dd\omega/(2\pi)=4\,\VarGa$
\cite{Miao2017,Hupfl2024}. For a static signal, the total
displacement QFI rate is $f(0)$, so tracing out internal-loss
channels gives $\dot F_{\rm lin}\leq f(0)$. At fixed variance,
$\dot F_{\rm lin}$ therefore depends on concentrating spectral
weight at zero frequency and collecting it through monitored
ports.

A resonantly driven passive cavity with $\kappa_i=0$ and
$\kappa_e=2\delta$ gives
$\dot F_{\rm lin}/\VarGa=8/\delta$~\cite[Sec.~S1]{SM}.
Normalizing to this value, we define
\begin{equation}
G_{\rm lin}=\frac{\delta\,\dot F_{\rm lin}}{8\,\VarGa}.
\label{eq:gain}
\end{equation}
Let $G_n^\star$ denote the maximum of $G_{\rm lin}$ over
admissible $n$-mode networks, coherent probes, and signal
profiles at fixed $\kappa_i$ and $\delta$. The advantage in
Eq.~\eqref{eq:introRn} is $R_n=G_n^\star/G_1^\star$.

\textit{Precision bound.}---For $\kappa_i>0$, every network
of Eq.~\eqref{eq:model} satisfying the pole floor
obeys~\cite[Secs.~S2 and S5]{SM}
\begin{equation}
G_{\rm lin}\leq G_n^\star
=\frac{\delta}{2\kappa_i}\left(1-\rho^{2n}\right),
\label{eq:lossy}
\end{equation}
where $\rho$ is defined in Eq.~\eqref{eq:introRn}. The bound
holds for any coherent probe and signal profile with
$\VarGa>0$, even with phase-preserving gain. As shown in
Fig.~\ref{fig:fraction}(b), $n$ modes recover at most a
fraction $1-\rho^{2n}$ of the internal-loss ceiling
$4/\kappa_i$ on $\dot F_{\rm lin}/\VarGa$.

A single cavity attains its optimum on resonance at critical
coupling ($\kappa_e=\kappa_i$) for $\kappa_i\geq\delta$ and
at the pole floor ($\kappa_e=2\delta-\kappa_i$)
otherwise~\cite[Secs.~S1 and S2]{SM}. Dividing $G_n^\star$
by this single-cavity optimum gives Eq.~\eqref{eq:introRn}
in the form
\begin{equation}
R_n=\sum_{k=0}^{n-1}\rho^{2k}.
\label{eq:Rn}
\end{equation}
For $0<\kappa_i<\delta$, each additional mode contributes
$R_{n+1}-R_n=\rho^{2n}$. At $\kappa_i=0$,
Eqs.~\eqref{eq:introRn} and \eqref{eq:lossy} give
$G_n^\star=R_n=n$ by continuity.

For $0<\kappa_i<\delta$ and $n\geq2$, equality in
Eq.~\eqref{eq:lossy} requires passivity, a single independent
external channel ($\mathrm{rank}\,K_L=1$), and all $n$ poles
at $-\delta$~\cite[Secs.~S2, S3, and S5]{SM}. If $A$ had two
independent eigenvectors at $-\delta$, a nonzero linear
combination would decouple from the external channel. By
Eq.~\eqref{eq:model}, its amplitude would decay at
$\kappa_i/2<\delta$, violating the pole floor. Thus $A$ must
have a single Jordan block, so the optimum requires an
$\mathrm{EP}_n$. Equality also requires a \emph{matched signal},
for which $v=V\psi$ is
parallel to the time-reversed intracavity field of the
monitored channel~\cite[Sec.~S3]{SM}.

In this regime, the optimal drift matrix is unique up to a
unitary change of mode basis~\cite[Sec.~S3]{SM}. The
reciprocal chain in Fig.~\ref{fig:fraction}(a) realizes it
with all resonators tuned to the probe. Only the first couples
to the external port, at rate $\kappa_e=2n\delta_0$, where
$\delta_0=\delta-\kappa_i/2$. The coupling between resonators
$m$ and $m+1$ is $J_m=\delta_0[(n^2-m^2)/(4m^2-1)]^{1/2}$,
with $1\leq m<n$. The alternating frequency shift
$V=\mathrm{diag}(1,-1,1,\ldots)$ maps $\psi$ to its complex
conjugate up to an overall phase, satisfying the matching
condition~\cite[Sec.~S3]{SM}. The chain thus attains
Eq.~\eqref{eq:lossy}. On resonance, it reflects a fraction
$\rho^{2n}$ of the incident power. For the matched signal,
this is exactly the fractional shortfall from the
internal-loss ceiling.

\textit{Physical picture.}---Energy balance explains the
connection between reflection and precision. For a passive
network, let $C$ denote the external coupling matrix, with
$K_L=C^\dagger C$. At the probe frequency, the response and
scattering matrices are $\chi=(-A)^{-1}$ and
$S=\openone-C\chi C^\dagger$, respectively. A static signal
gives $\dot F_{\rm lin}=4\lVert C\chi v\rVert^2$.
For $\kappa_i>0$, the output energy balance is
$\openone-SS^\dagger=\kappa_i C\chi\chi^\dagger C^\dagger$.
Together with the corresponding input balance, this
yields~\cite[Secs.~S2 and S4]{SM}
\begin{equation}
\frac{\dot F_{\rm lin}}{4\,\VarGa}
\leq\lVert C\chi\rVert^2
=\lVert\chi C^\dagger\rVert^2
=\frac{1-s_{\min}^2}{\kappa_i},
\nonumber
\end{equation}
where $s_{\min}$ is the smallest singular value of $S$ and
$1-s_{\min}^2$ the maximum fraction of incident power absorbed.
The maximum photon dwell time $\lVert\chi C^\dagger\rVert^2$
is the largest ratio of stored photon number to incident
photon flux. For a matched signal, $\dot F_{\rm lin}/\VarGa$
equals four times this dwell time.

Passivity bounds all singular values by unity, so their
product $|\det S|$ cannot exceed $s_{\min}$.
Thus~\cite[Sec.~S2]{SM}
\begin{equation}
s_{\min}\geq|\det S|
=\prod_{k=1}^{n}
\Bigl|1-\frac{\kappa_i}{\delta_k-i\Delta_k}\Bigr|
\geq\rho^n,
\nonumber
\end{equation}
where $\delta_k\geq\delta$ and $\Delta_k$ are the amplitude
decay rate and detuning of pole $k$. This recovers
Eq.~\eqref{eq:lossy} for passive networks. For
$0<\kappa_i<\delta$, the product is minimized when all poles
coincide at $-\delta$. Even at the optimal resonance EP,
the minimum fraction of incident power that emerges from the
external ports is $s_{\min}^2=\rho^{2n}>0$. In the unitarily equivalent cascade
of identical resonators~\cite[Sec.~S3]{SM}, each stage
transmits a fraction $\rho^2$ of its input power on resonance.
Stage $k$ absorbs $(1-\rho^2)\rho^{2(k-1)}$ of the original
power. Relative to the first stage, this gives
$\rho^{2(k-1)}$, the $k$th term of Eq.~\eqref{eq:Rn}.

Without internal loss, the maximum dwell time is the largest
eigenvalue of the Wigner--Smith time-delay matrix
$Q=-iS^\dagger\partial_\omega S$
\cite{Wigner1955,Smith1960,Texier2016,Rotter2017}. Each pole
contributes $2\delta_k/(\delta_k^2+\Delta_k^2)\leq2/\delta$
to $\mathrm{tr}\,Q$
\cite{Borwein1996,Ninness1997}~\cite[Sec.~S2]{SM}. At the
optimal $\mathrm{EP}_n$, each pole reaches this limit and
rank-one coupling concentrates the full delay $2n/\delta$
in one channel. This gives the $n$-fold advantage at
unchanged pole decay rates.

Without the pole floor, a single lossless cavity could match
this delay at amplitude decay rate $\delta/n$. For
$\kappa_i>0$, a critically coupled cavity can then reach
$\dot F_{\rm lin}/\VarGa=4/\kappa_i$
\cite{Gorecki2025,Nadarloo2026}. Even at the same pole decay
rate, the EP sensor can take longer to settle than the single
cavity because polynomial factors multiply the exponential
decay at the EP. At equal
settling time, split poles can therefore outperform the
EP~\cite[Sec.~S7]{SM}.

With phase-preserving gain, the largest singular value of
the scattering matrix can exceed unity. The noise occupation
$\bar n_v=v^\dagger Pv/\lVert v\rVert^2$ of the signal mode
gives $\VarGa=(1+2\bar n_v)\lVert v\rVert^2$. For
$0<\kappa_i<\delta$, weighting the internal amplitudes by
the noise covariance of the same network without internal
loss yields a contraction whose determinant depends only on
the poles. The resulting bound is~\cite[Sec.~S5]{SM}
\begin{equation}
\frac{G_{\rm lin}}{G_n^\star}
\leq
\biggl[1+
\frac{4(1-\rho^{2n})\,\bar n_v^2}
{\rho^{2n}+2\bar n_v}
\biggr]^{-1}.
\label{eq:gaincost}
\end{equation}
For $\bar n_v>0$, Eq.~\eqref{eq:gaincost} gives
$G_{\rm lin}<G_n^\star$. If gain is present but
$\bar n_v=0$, the vectors $v,A^\dagger v,\ldots$ span a
passive subspace of dimension $m<n$, so
$G_{\rm lin}\leq G_m^\star<G_n^\star$~\cite[Sec.~S5]{SM}.

\textit{Fixed flux and nonclassical probes.}---In passive
networks at fixed incident photon flux $\Phi$, the dwell time
enters twice, through probe buildup and signal extraction.
For a coherent probe,
$\VarGa=\lVert V\psi\rVert^2\leq\lVert V\rVert^2N_{\rm coh}$,
where $N_{\rm coh}=\lVert\psi\rVert^2$ is the stored photon
number. On the optimal chain, the alternating shift saturates
this inequality, preserving the advantage $R_n$ per stored
photon for $\lVert V\rVert\leq1$. Combining the loading bound
$N_{\rm coh}/\Phi\leq(1-\rho^{2n})/\kappa_i$ with
Eq.~\eqref{eq:lossy} gives~\cite[Sec.~S4]{SM}
\begin{equation}
\frac{\dot F}{\Phi}
\leq
4\eta\lVert V\rVert^2
\Bigl[\frac{1-\rho^{2n}}{\kappa_i}\Bigr]^2,
\label{eq:flux}
\end{equation}
where $\dot F$ is the detected QFI rate and $0<\eta\leq1$
the common detection efficiency. For $0<\kappa_i<\delta$,
the $\mathrm{EP}_n$ chain driven through its end port maximizes
probe loading, and alternating shifts of equal magnitude
maximize signal extraction. The coherent advantage per incident photon is
therefore $R_n^2$, approaching $n^2$ as $\kappa_i\to0$.

For $n=2$ and ideal detection, the lossless limit of
Eq.~\eqref{eq:flux} recovers the maximum coherent QFI per
incident photon on the exceptional surface of an asymmetric
microring \cite{Cook2026}. For the two-ring $\mathrm{EP}_2$ of Ref.~\cite{Wiersig2026},
the loss threshold for a QFI advantage per incident photon
increases from $\kappa_i/\delta=2-\sqrt{2}$ for a shift of
the far ring alone to $\kappa_i/\delta=1$ for opposite
shifts at the same signal norm~\cite[Sec.~S7]{SM}.

Now consider arbitrary probes with mean incident photon
number $\bar N$, including probes entangled with ancillary
modes that bypass the sensor. For $\kappa_i>0$, purification
\cite{Escher2011,Demkowicz2012} gives the full QFI
bound~\cite[Sec.~S4]{SM}
\begin{equation}
\frac{F_Q}{\bar N}
\leq
\frac{4\eta\lVert V\rVert^2}{\kappa_i^2}
\frac{(1-\rho^{2n})^2}{1-\eta\rho^{2n}}.
\nonumber
\end{equation}
For $0<\kappa_i<\delta$, the same $\mathrm{EP}_n$ chain
with alternating shifts attains the asymptotic optimum. Homodyne detection of a
narrowband displaced squeezed probe \cite{Caves1981}
approaches this bound as $\bar N\to\infty$ with
$1\ll N_{\rm sq}\ll\bar N$, where $N_{\rm sq}$ is the mean
photon number due to squeezing~\cite[Sec.~S4]{SM}.

The asymptotic advantage over an equally optimized single
cavity at the same signal norm is
$R_n^2(1-\eta\rho^2)/(1-\eta\rho^{2n})$. With ideal detection
this reduces to $R_n$. The single cavity returns a larger
fraction of the incident light ($\rho^2$ versus $\rho^{2n}$)
and thus retains more squeezing. In this limit the quantum
bound equals the maximum dwell time multiplied by the QFI
rate limit $4\lVert V\rVert^2/\kappa_i$ per stored photon,
including photons from squeezing
\cite{Gorecki2025}~\cite[Sec.~S6]{SM}. These fixed-flux
bounds assume passivity because gain draws additional energy
from the pump~\cite[Sec.~S5]{SM}.

\begin{figure}[t]
\centering
\includegraphics[width=\linewidth]{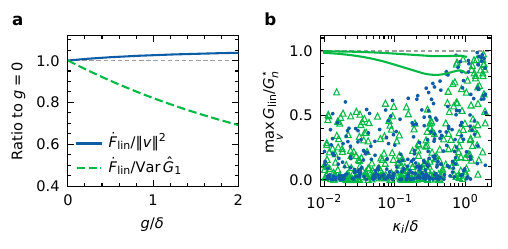}
\caption{Phase-preserving gain with ideal monitoring of all
external outputs.
(a) In the two-mode chain of Fig.~\ref{fig:fraction}(a) at
$\kappa_i/\delta=1/2$, adding equal gain and loss rates $g$
to the first resonator preserves the $\mathrm{EP}_2$ at $-\delta$.
For alternating shifts, the curves show
$\dot F_{\rm lin}/\lVert v\rVert^2$ (solid blue) and
$\dot F_{\rm lin}/\VarGa$ (dashed green), each normalized to
its value at $g=0$.
(b) $G_{\rm lin}/G_n^\star$ maximized over $v=V\psi$.
For each random two- or three-mode network, the bound
$G_n^\star$ uses that network's minimum pole decay rate
$\delta$. Blue circles denote passive networks and open green
triangles denote networks with gain. Green curves show the chain in (a)
for $\kappa_i\leq\delta$ at $g/\delta=0.2$ (upper) and $1$
(lower). The gray dashed line marks unity.}
\label{fig:gain}
\end{figure}

\textit{Effect of gain.}---We return to coherent probes and
ideal monitoring of all external outputs, comparing sensors at
fixed generator variance. In Fig.~\ref{fig:gain}(a), adding
equal gain and loss rates to the first resonator preserves
the dimer's drift matrix and its $\mathrm{EP}_2$. At fixed
$\lVert v\rVert$, $\dot F_{\rm lin}$ increases toward saturation
while $\VarGa$ grows linearly with gain. For this dimer, the
normalized rate $G_{\rm lin}$ decreases monotonically~\cite[Sec.~S5]{SM}.
Even after signal optimization, networks with gain fall strictly
below the passive optimum for $0<\kappa_i<\delta$
[Eq.~\eqref{eq:gaincost} and Fig.~\ref{fig:gain}(b)].

However, the signal can also modify the fluctuations of the
amplified field~\cite{Deuyekbe2026}. To determine whether the
information carried by these fluctuations can compensate for
the shortfall in $G_{\rm lin}$, we consider the full QFI rate.
For Gaussian outputs, the displacement and covariance
contributions add, giving
$\dot F=\dot F_{\rm lin}+\dot F_{\rm cov}$~\cite{Monras2013}.
Since the variances of the linear and quadratic parts of
$\hat G$ likewise add, the normalized information
$G=\delta\dot F/(8\VarG)$ is a variance-weighted average of
the corresponding normalized rates. Thus, $G$ can exceed
$G_n^\star$ only if the normalized covariance contribution does.

To bound this contribution, we examine the dynamics of photon
populations and intermode coherences. These quadratic observables
can be written as $a^\dagger Xa$, where the Hermitian matrix $X$
specifies the observable. Their homogeneous evolution is governed
by the linear map $\mathcal L X=A^\dagger X+XA$. Its poles
$\lambda_j^*+\lambda_k$ have decay rates of at least $2\delta$.
For signal profile $V$, the matrices
$V,\mathcal LV,\mathcal L^2V,\ldots$ span a space of dimension
$d\leq n^2$.

Purification using the discarded internal-loss
outputs~\cite{Escher2011,Demkowicz2012,YangD2026} allows us to
apply the displacement bound in this space with decay floor
$2\delta$~\cite[Sec.~S6]{SM}. For $0<\kappa_i<\delta$, this
gives $G\leq G_n^\star$ whenever $d\leq 2n$, covering every
dimer ($d\leq 4$) and every full-order $\mathrm{EP}_n$
($d\leq 2n-1$). At fixed $n$, sufficiently weak or strong loss
removes this dimension restriction. For $\kappa_i\geq\delta$,
$G\leq G_n^\star$ follows from the loss-channel
bound~\cite{Gorecki2025,Wan2022}. At intermediate loss, the
general bound remains open for active networks with split poles
and $d>2n$ ($n\geq 3$).

At fixed incident power, phase-preserving gain can still improve
the output signal-to-noise ratio near the lasing
threshold~\cite{Zhang2019}. As the threshold approaches,
intracavity fluctuations grow and the slowest decay rate falls
below any fixed floor $\delta>0$ in Eq.~\eqref{eq:lossy}.

Phase-sensitive amplification, however, can exceed this bound
even at fixed $\delta$. In a degenerate parametric amplifier,
squeezing the conjugate quadrature reduces the generator
variance for displacements along the slowly decaying quadrature,
raising $G_{\rm lin}$ despite the amplified output
noise~\cite[Sec.~S5]{SM}.

\begin{figure}[t]
\centering
\includegraphics[width=\linewidth]{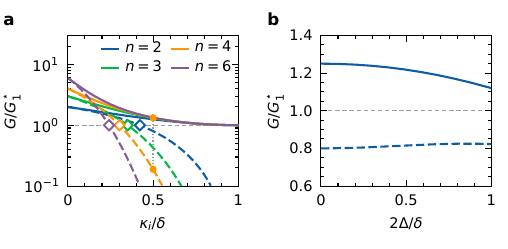}
\caption{Signal profile and pole splitting in passive chains
($G=G_{\rm lin}$). Colored curves show alternating (solid)
and uniform (dashed) frequency shifts. Gray dashed
lines mark the optimal single-cavity benchmark.
(a) For the resonantly driven $\mathrm{EP}_n$ chains of
Fig.~\ref{fig:fraction}(a), open diamonds mark where the
uniform shift matches the benchmark. At $n=4$ and
$\kappa_i/\delta=1/2$, the filled circles mark
$G/G_1^\star=1.33$ (alternating) and $0.19$ (uniform).
(b) For two resonators at $\kappa_i/\delta=1/2$, varying
$J_1=[(3\delta/4)^2+\Delta^2]^{1/2}$ splits the poles to
$-\delta\pm i\Delta$ at fixed loading and probe.}
\label{fig:rules}
\end{figure}

\textit{Signal profile and robustness.}---To see how the
signal profile affects EP sensing \cite{GhoshB2026}, consider
the optimal passive chain of Fig.~\ref{fig:fraction}(a) driven
on resonance through its monitored end port. For diagonal $V$,
reciprocity makes the derivative of the reflected amplitude
proportional to $\sum_j V_{jj}\psi_j^2$. Successive fields
differ in phase by $\pi/2$, so their squares alternate in sign.
Alternating shifts add constructively, while uniform shifts
partially cancel. Both satisfy $V^2=\openone$, giving equal
generator variance at fixed stored photon number. For
$0\leq\kappa_i\leq\delta$, alternating shifts attain $R_n$,
whereas uniform shifts give
$G_{\rm uni}/G_1^\star=n^2\rho^{2(n-1)}/R_n$, which can fall
below unity, as shown in Fig.~\ref{fig:rules}(a). The uniform-shift result extends to the unitarily
equivalent cascade \cite{Livsic1973} because $V=\openone$ is
basis independent~\cite[Secs.~S3 and S7]{SM}.

For the dimer at $\kappa_i/\delta=1/2$ [Fig.~\ref{fig:rules}(b)],
switching from alternating to uniform shifts at the EP reduces
$G/G_1^\star$ from $1.25$ to $0.80$. With alternating shifts,
splitting the poles to $-\delta\pm i\Delta$ preserves signal
matching and reduces the information only quadratically in
$\Delta/\delta$ near the EP~\cite[Sec.~S7]{SM}.

In the presence of fabrication errors, this weak dependence on
frequency splitting can favor operation slightly away from
the EP. For $0<\kappa_i<\delta$, attaining Eq.~\eqref{eq:lossy}
requires all poles to coalesce at $-\delta$. Even small errors
can then reduce a pole's decay rate below $\delta$. To guarantee
the pole floor, the nominal decay rates must therefore exceed
$\delta$ by a finite margin.

A small deliberate frequency splitting can reduce the required
margin by making the poles less sensitive to fabrication errors.
Near the optimum, the information penalty is linear in this
margin but quadratic in the frequency offsets from the
probe~\cite[Secs.~S2 and S7]{SM}.

To quantify this trade-off, we consider static perturbations
$H\rightarrow H+\mathcal E$, with $\mathcal E=\mathcal E^\dagger$
and $\lVert\mathcal E\rVert\leq\varepsilon\delta$. For each
design, we hold the external loading and internal loss fixed
and require every pole to satisfy the decay-rate floor for
all allowed perturbations. At an $\mathrm{EP}_n$, the largest
reduction in a pole's decay rate scales as
$\delta\varepsilon^{1/n}$~\cite{Burke2003}, requiring a
comparable decay margin and a fractional loss of order
$\varepsilon^{1/n}$ in the nominal information. In a detuned
cascade, the reduced pole sensitivity~\cite{BauerFike1960}
allows us to balance the two penalties with a frequency spread
of order $\delta\varepsilon^{1/(n+1)}$ and a common decay
margin of order $\delta\varepsilon^{2/(n+1)}$.

Let $G_{\rm robust}^\star$ denote the maximum information of
the unperturbed design over coherent probes, signal profiles,
and passive networks satisfying this robustness constraint.
For fixed $n\geq2$ and $0<\kappa_i<\delta$, we
obtain~\cite[Sec.~S7]{SM}
\begin{equation}
1-\frac{G_{\rm robust}^\star}{G_n^\star}
=\Theta\!\left(\varepsilon^{2/(n+1)}\right),
\qquad \varepsilon\rightarrow0.
\label{eq:robust}
\end{equation}
Since $2/(n+1)>1/n$, a sensor with deliberately split poles
retains more nominal information than an exact EP under the
same decay-rate guarantee for sufficiently small fabrication
errors.

\textit{Experimental realization.}---A single chain of flux-tunable
superconducting resonators~\cite{Krantz2013} can test
Fig.~\ref{fig:rules}(a) without a reference cavity or absolute
photon-number calibration. After calibrating flux
crosstalk~\cite{Dai2021} and individual responsivities, local
flux changes produce equal-magnitude shifts of uniform or
alternating sign. At fixed resonant drive, homodyne detection
measures the reflected signal slope and quadrature noise.
For an ideal $\mathrm{EP}_4$ at $\kappa_i/\delta=1/2$,
alternating shifts yield $7.1$ times the information of
uniform shifts, corresponding to a $2.7$-fold increase in
slope magnitude at equal noise. Simulations incorporating
fabrication errors and flux fluctuations are presented in
Sec.~S8~\cite{SM}.

Testing $R_n$ requires an optimally coupled reference cavity
at the same internal loss and pole floor. Both devices can
share a near-quantum-limited amplifier~\cite{Macklin2015},
with independently calibrated generator variances, decay
rates, and readout noise.

\textit{Conclusion.}---We have established when exceptional
points can enhance sensing precision and quantified the
maximum attainable advantage over an optimal single cavity.
For coherent probes at fixed variance of the linearized
signal generator and a common minimum decay rate $\delta$,
$n\geq2$ resonators offer an advantage in displacement QFI
rate precisely when $\kappa_i<\delta$. The maximum
enhancement $R_n$ of Eq.~\eqref{eq:introRn} approaches $n$
at weak loss. For $0<\kappa_i<\delta$, attaining this limit
requires a passive $\mathrm{EP}_n$ with a matched signal,
while phase-preserving gain falls strictly short. The
enhancement originates from increased photon dwell time and
can be realized without resolving resonance splitting. In the
resonantly driven chain, switching from alternating to uniform
shifts can reduce the enhancement below unity at unchanged
photon dwell time. Under small, bounded static Hamiltonian
errors, deliberate frequency splitting can protect the pole
floor with less nominal information loss than exact coalescence.

\begin{samepage}
\textit{AI Use Disclosure.}---Claude and GPT-6.2 assisted
with developing and validating numerical simulations
using NumPy, SciPy, and QuTiP, as well as language editing of the manuscript.
\par
\end{samepage}

\textit{Data availability.}---No experimental data were
generated in this work. The simulation data and code
supporting the findings are available from the
corresponding author upon reasonable request and will
be deposited in a persistent repository upon acceptance.

\nocite{Braunstein1994,Tsang2011,Gammelmark2014,Monras2013,Miao2015,Braginsky2000,Smith1960,WiersigPRR2026,Bouchet2021,Gardiner1993,Carmichael1993,Lodahl2017,Heebner2002,BauerFike1960,Grenander1954}
\bibliography{references}

\clearpage
\onecolumngrid

\setcounter{equation}{0}
\setcounter{figure}{0}
\setcounter{section}{0}
\setcounter{secnumdepth}{2}
\renewcommand{\theequation}{S\arabic{equation}}
\renewcommand{\thefigure}{S\arabic{figure}}
\renewcommand{\thesection}{S\arabic{section}}
\renewcommand{\theHequation}{S.\arabic{equation}}
\renewcommand{\theHfigure}{S.\arabic{figure}}
\renewcommand{\theHsection}{S.\arabic{section}}
\makeatletter
\renewcommand{\p@section}{}
\makeatother

\ExplSyntaxOn
\tl_new:N \l_supp_title_tl
\tl_new:N \l_supp_affil_tl
\seq_new:N \l_supp_authors_seq
\cs_set_protected:Npn \title #1 { \tl_set:Nn \l_supp_title_tl {#1} }
\cs_set_protected:Npn \author #1
  { \seq_put_right:Nn \l_supp_authors_seq {#1} }
\cs_set_protected:Npn \affiliation #1 { \tl_set:Nn \l_supp_affil_tl {#1} }
\cs_set_protected:Npn \maketitle {
  \begin{center}
    {\large\bfseries \tl_use:N \l_supp_title_tl \par}
    \vspace{0.6em}
    \seq_use:Nnnn \l_supp_authors_seq {~and~} {,~} {,~and~} \par
    {\small\itshape \tl_use:N \l_supp_affil_tl \par}
  \end{center}
}
\ExplSyntaxOff
\begin{bibunit}[apsrev4-2]
\makeatletter
\def\@extra@b@citeb{.SI}
\def\@extra@binfo{.SI}
\@startbibunitorrelax
\immediate\write\@bibunitaux{\string\citation{REVTEX42Control,apsrev42Control}}

\let\thebibliography\NAT@thebibliography
\let\endthebibliography\endNAT@thebibliography
\makeatother

\title{Supplemental Material for\\ ``Precision Limits of Exceptional-Point Sensing under Internal Loss and Gain''}
\author{Amer Abdulghani}
\author{Salah Abdo}
\author{Khalil As'ham}
\author{Haroldo T. Hattori}
\author{Andrey E. Miroshnichenko}
\affiliation{School of Engineering and Technology, University of New South Wales at Canberra, Canberra, ACT 2610, Australia}

\maketitle

\section{Quantum noise model}
\label{sec:model}

\subsection{Quantum Langevin equations}
\label{sec:langevin}

We consider a phase-preserving linear network of $n$ coupled bosonic
modes $a=(a_1,\ldots,a_n)^{\mathrm T}$ driven by a coherent probe.
In the frame rotating at the probe frequency, the Hamiltonian is
$a^\dagger(H+\theta V)a$, where $H$ and $V$ are Hermitian matrices.
The diagonal elements of $H$ give the resonator detunings and the
off-diagonal elements give the couplings. The matrix $V$ specifies
how the weak static signal $\theta$ perturbs the network. For example,
$V=\openone$ shifts all resonance frequencies by $\theta$.

The modes couple to external loss and gain ports with input fields
$b_L$ and $b_G$, respectively. The rows of $C_L$ and $C_G$ give the
corresponding coupling amplitudes. Each mode also loses photons at
rate $\kappa_i$ to an independent, unmonitored bath. We collect the
bath inputs in $b_i$. The input fields obey
$[b_j(t),b_k^\dagger(t')]=\delta_{jk}\delta(t-t')$,
and all inputs except the coherent probe are in vacuum. For Markovian baths, standard
input--output theory~\cite{Gardiner1985,GardinerZoller,Clerk2010,Combes2017}
gives the quantum Langevin equation
\begin{equation}
\begin{aligned}
\dot a&=Aa-C_L^\dagger b_L+C_G^\dagger b_G^\dagger
-\sqrt{\kappa_i}\,b_i-i\theta Va,\\
A&=-iH-\tfrac12\bigl(K_L-K_G+\kappa_i\openone\bigr),
\end{aligned}
\label{eq:Slangevin}
\end{equation}
where $K_L=C_L^\dagger C_L$ and $K_G=C_G^\dagger C_G$ are the
external loss and gain rate matrices. Since these rates refer to
photon numbers, external loss and gain contribute $-K_L/2$ and
$+K_G/2$, respectively, to the amplitude drift. Denoting complex
conjugation by an overbar, we write the output fields as
\begin{equation}
\begin{aligned}
b_{L,\rm out}&=b_L+C_La,\\
b_{i,\rm out}&=b_i+\sqrt{\kappa_i}\,a,\\
b_{G,\rm out}&=b_G+\bar C_G a^\dagger .
\end{aligned}
\label{eq:Sio}
\end{equation}
A loss port exchanges photons with the network, whereas a gain port
creates photon pairs, with one photon entering the network and the
other leaving through the port. This pair creation accounts for the
appearance of $b_G^\dagger$ in Eq.~\eqref{eq:Slangevin} and
$a^\dagger$ in Eq.~\eqref{eq:Sio}, both written as columns of
creation operators. It also explains why gain adds noise even when
the gain inputs are in vacuum.

The photons emitted through the gain ports are accessible to
measurement. We therefore include these ports in the ideal monitoring
of all external outputs, leaving only the internal-loss outputs
unobserved.

At $\theta=0$, the eigenvalues of $A$ are the poles
$\lambda_k=-\delta_k+i\nu_k$. Here $\delta_k$ is the amplitude
decay rate and $-\nu_k$ is the resonance frequency relative to the
probe. We impose the pole floor $\delta_k\geq\delta>0$ for every
$k$. At an exceptional point, polynomial factors in time can
multiply the decaying exponential and prolong the settling time, as discussed
in Sec.~\ref{sec:settling}.

\subsection{Steady state and generator variance}
\label{sec:generator}

We evaluate the steady state at $\theta=0$. A coherent probe of
constant amplitude $\alpha_{\rm in}$ incident through the external
loss ports produces the mean field
$\psi=\langle a\rangle=A^{-1}C_L^\dagger\alpha_{\rm in}$.
Writing $a=\psi+\delta a$, we find that the fluctuations $\delta a$
obey Eq.~\eqref{eq:Slangevin} with vacuum inputs.

A vacuum input at a loss port adds no photons. At a gain port,
the creation operator in Eq.~\eqref{eq:Slangevin} gives a nonzero
contribution because $\langle b_{G,j}(t)b_{G,k}^\dagger(t')\rangle
=\delta_{jk}\delta(t-t')$. Noise that entered a time $s$ earlier
has evolved under $e^{As}$. The stationary, normally ordered
occupation matrix $P_{jk}=\langle\delta a_k^\dagger\delta a_j\rangle$
is therefore $P=\int_0^\infty e^{As}K_Ge^{A^\dagger s}\,\dd s$.
The integrand vanishes as $s\to\infty$ because the network is
stable. Integrating its derivative gives
\begin{equation}
AP+PA^\dagger=-K_G .
\label{eq:SP}
\end{equation}

The signal Hamiltonian is $\theta\hat G$, with $\hat G=a^\dagger Va$.
Substituting $a=\psi+\delta a$ and dropping a constant gives
\begin{equation}
\hat G=\hat G_1+\hat G_2,\qquad
\hat G_1=v^\dagger\delta a+\delta a^\dagger v,\qquad
\hat G_2=\delta a^\dagger V\delta a,\qquad v=V\psi .
\label{eq:Sparts}
\end{equation}
The linear term $\hat G_1$ displaces the output fields, whereas the
quadratic term $\hat G_2$ can modify their noise covariance. Since
the fluctuations are Gaussian with zero mean, all odd moments vanish.
The two terms are therefore uncorrelated, and their variances add.
Using $\langle\delta a_j\delta a_k\rangle=0$ to evaluate the remaining
Gaussian moments gives
\begin{equation}
\VarG=\VarGa+\VarGb,\qquad
\VarGa=v^\dagger(\openone+2P)v,\qquad
\VarGb=\tr(PV^2)+\tr(PVPV).
\label{eq:Svars}
\end{equation}

In a passive network $K_G=0$, so $P=0$ and $\VarGb=0$.
The remaining variance $\VarGa=\lVert V\psi\rVert^2$ equals the
stored photon number $\lVert\psi\rVert^2$ whenever $V^2=\openone$.
This includes both uniform and alternating frequency shifts of
unit magnitude. Gain adds $2v^\dagger Pv$ to $\VarGa$ and can also
make $\VarGb$ nonzero. We first relate $\VarGa$ to the information
carried by the mean output field. Section~\ref{sec:fullqfi} treats
the information carried by the covariance.

\subsection{Fisher information of the output field}
\label{sec:sumrule}

Consider a single mode in vacuum whose amplitude changes by
$\theta\beta$. Homodyne detection along the displacement measures
a quadrature whose mean changes by $\theta|\beta|$ and whose
variance is $1/4$. The Fisher information for $\theta$ is then
$4|\beta|^2$, equal to the quantum Fisher information
(QFI)~\cite{Braunstein1994}. For Gaussian noise with quadrature
variance $\mathcal M/4$, the displacement contribution becomes
$4|\beta|^2/\mathcal M$.

A static signal displaces an output field by a constant
$\theta\beta$. The normalized mode collected over a time $T$,
$T^{-1/2}\int_0^T b_{\rm out}(t)\,\dd t$, is displaced by
$\theta\beta\sqrt T$. For long records, the information per
unit time approaches $4|\beta|^2/\mathcal M$, where $\mathcal M$
is the noise at zero frequency in units of vacuum noise.
For several outputs, let $\beta$ be the vector of displacement slopes
and $\mathcal M$ the corresponding symmetrized noise matrix. Combining
the measured quadratures with weights set by
$\mathcal M^{-1}\beta$ gives an information rate of
$4\beta^\dagger\mathcal M^{-1}\beta$.

To derive the sum rule, we first assume that every output is
monitored, including the internal-loss channels. We stack the
couplings and inputs as
$\Call=(C_L;\sqrt{\kappa_i}\,\openone;C_G)$ and
$b_{\rm in}=(b_L;b_i;b_G^\dagger)$, using the same ordering for
$b_{\rm out}$. The matrix
$\mathcal J=\mathrm{diag}(\openone,\openone,-\openone)$ accounts
for the opposite signs of loss and gain. Taking the adjoint of the
gain output in Eq.~\eqref{eq:Sio} and using Eq.~\eqref{eq:Slangevin}
gives
\begin{equation}
\dot a=Aa-\Call^\dagger\mathcal Jb_{\rm in}-i\theta Va,\qquad
b_{\rm out}=b_{\rm in}+\Call a,\qquad
A+A^\dagger=-\Call^\dagger\mathcal J\Call .
\end{equation}

We now allow the signal to vary in time to determine how the
information is distributed over frequency. To first order in the
signal, the change in the mean field is driven by $-i\theta v$.
The term $-i\theta V\delta a$ affects the covariance and is treated
in Sec.~\ref{sec:fullqfi}. For a signal component of amplitude
$\theta$ at frequency $\omega$, the response matrix is
$\chi(\omega)=(-i\omega-A)^{-1}$. Keeping the displacement and
the unperturbed noise gives
\begin{equation}
b_{\rm out}=\mathcal S(\omega)\,b_{\rm in}-i\theta\,\Call\chi(\omega)v,\qquad
\mathcal S(\omega)=\openone-\Call\chi(\omega)\Call^\dagger\mathcal J .
\end{equation}
The first term sets the output noise matrix
$\mathcal S\mathcal S^\dagger$ in units of vacuum noise, while the
second gives the signal displacement. Substituting both into the
Gaussian QFI formula gives the displacement QFI spectrum~\cite{Braunstein1994,Tsang2011,Gammelmark2014}
\begin{equation}
f(\omega)=4v^\dagger\chi^\dagger\Call^\dagger
(\mathcal S\mathcal S^\dagger)^{-1}\Call\chi v .
\label{eq:Sf}
\end{equation}
For a static signal, homodyne detection with one fixed phase per
port and a weighted sum of the records attains the rate $f(0)$.
For a real sinusoidal signal at frequency $\omega_0>0$, the rate
per unit mean-square signal amplitude is
$[f(\omega_0)+f(-\omega_0)]/2$. For static signals we write
$\chi=\chi(0)$.

We can express $f(\omega)$ directly in terms of the adjoint
response $\chi^\dagger$. The scattering matrix is invertible
because it preserves the field commutators,
$\mathcal S\mathcal J\mathcal S^\dagger=\mathcal J$.
Using $A+A^\dagger=-\Call^\dagger\mathcal J\Call$ and
$(\chi^\dagger)^{-1}=i\omega-A^\dagger$, we obtain
\begin{equation}
\mathcal S\,\Call\chi^\dagger
=\Call\chi\bigl(\chi^{-1}-\Call^\dagger\mathcal J\Call\bigr)\chi^\dagger
=\Call\chi\,(-i\omega+A^\dagger)\,\chi^\dagger
=-\Call\chi .
\end{equation}
Thus $\mathcal S^{-1}\Call\chi=-\Call\chi^\dagger$, and
Eq.~\eqref{eq:Sf} reduces to
\begin{equation}
f(\omega)=4\lVert\Call\chi(\omega)^\dagger v\rVert^2 .
\label{eq:Srev}
\end{equation}

To integrate this spectrum, we combine Eqs.~\eqref{eq:Slangevin}
and \eqref{eq:SP} to obtain
\begin{equation}
A(\openone+2P)+(\openone+2P)A^\dagger=-\Call^\dagger\Call .
\label{eq:SSigma}
\end{equation}
As in Eq.~\eqref{eq:SP}, stability gives the integral solution
$\openone+2P=\int_0^\infty e^{At}\Call^\dagger\Call e^{A^\dagger t}\,\dd t$.
By Parseval's theorem, this integral equals
$\int_{-\infty}^{\infty}\chi(\omega)\Call^\dagger\Call\chi(\omega)^\dagger\,\dd\omega/(2\pi)$.
Taking the quadratic form with $v$ and using
Eqs.~\eqref{eq:Svars} and \eqref{eq:Srev} gives the sum rule
\begin{equation}
\int_{-\infty}^{\infty}f(\omega)\,\frac{\dd\omega}{2\pi}=4\,\VarGa .
\label{eq:Ssumrule}
\end{equation}

At fixed $\VarGa$, every network has the same integrated
displacement information when all outputs are collected.
Concentrating more of this information near zero frequency leaves
less at other frequencies~\cite{Miao2015,Braginsky2000,Miao2017}.
For a static signal, collecting all outputs would give a displacement
QFI rate of $f(0)$. Since discarding the inaccessible internal-loss
outputs cannot increase this information, the monitored external
outputs satisfy $\dot F_{\rm lin}\leq f(0)$. We define the dimensionless
normalized information as in Eq.~(3) of the Letter,
\begin{equation}
G_{\rm lin}=\frac{\delta\,\dot F_{\rm lin}}{8\,\VarGa}.
\label{eq:SG}
\end{equation}

A single passive cavity illustrates this normalization. We drive
the cavity on resonance and take $V=1$, so $\VarGa=|\psi|^2$ is
the stored photon number. For external coupling rate $\kappa_e$,
the amplitude decay rate is $\delta_1=(\kappa_e+\kappa_i)/2$.
The pole floor requires $\delta_1\geq\delta$.
With $\chi(0)=1/\delta_1$, Eq.~\eqref{eq:Srev} gives
$f(0)/\VarGa=8/\delta_1$. If $\kappa_i=0$ and $\delta_1=\delta$,
all this information reaches the external port and $G_{\rm lin}=1$.
Without a pole floor, the information rate per stored photon in
this lossless cavity would grow without bound as $\delta_1\to0$.

For $\kappa_i>0$, a fraction $\kappa_i/(\kappa_e+\kappa_i)$ of the
information leaves through the internal bath. The information
rate per stored photon at the external port is
\begin{equation}
\frac{\dot F_{\rm lin}}{\VarGa}=\frac{4\kappa_e}{\delta_1^2}
=\frac4{\kappa_i}\Bigl[1-\Bigl(1-\frac{\kappa_i}{\delta_1}\Bigr)^2\Bigr].
\label{eq:Sonecavity}
\end{equation}
The squared term is the fraction of incident power reflected on
resonance. It is also the fractional shortfall from the limit
$4/\kappa_i$. For $\kappa_i\geq\delta$, critical coupling
($\kappa_e=\kappa_i$) eliminates reflection and attains this limit.
For $0<\kappa_i<\delta$, the optimal cavity operates at the floor
$\delta_1=\delta$ and reflects a fraction $\rho^2$ of the incident
power, where $\rho=1-\kappa_i/\delta$. Section~\ref{sec:proof}
shows that the smallest fraction a passive $n$-mode network can
return in this regime is $\rho^{2n}$.

\section{Precision bound for passive networks}
\label{sec:proof}

We derive the passive bound in Eq.~(4) of the Letter. Without internal loss,
the longest photon dwell time sets the limit. With internal loss, the key
quantity is the smallest fraction of incident power that the external ports
must return.

\subsection{Lossless networks}
\label{sec:lossless}

We first bound the information spectrum in Eq.~\eqref{eq:Srev}. The following
estimate also applies to networks with gain and will be useful in
Sec.~\ref{sec:fullqfi}. Let $\Gamma\succ0$ and $K\succeq0$ satisfy
$A\Gamma+\Gamma A^\dagger=-K$. For Hermitian matrices we write $X\preceq Y$
when $Y-X$ is positive semidefinite.

With $\chi=\chi(\omega)$ and $\chi^{-\dagger}=(\chi^\dagger)^{-1}$, the
frequency terms cancel in $\chi^{-1}\Gamma+\Gamma\chi^{-\dagger}=K$.
Multiplying on the left by $\chi$ and on the right by $\chi^\dagger$ gives
$\chi K\chi^\dagger=\Gamma\chi^\dagger+\chi\Gamma$. Taking the trace after
weighting by $\Gamma^{-1}$ gives
\begin{equation} \tr\bigl(\Gamma^{-1/2}\chi K\chi^\dagger\Gamma^{-1/2}\bigr)=2\,\mathrm{Re}\tr\chi=\ell(\omega),\qquad
\ell(\omega)=\sum_{k=1}^n\frac{2\delta_k}{\delta_k^2+(\omega+\nu_k)^2}.
\label{eq:Strace}
\end{equation}
Every eigenvalue of a positive semidefinite matrix is at most its trace. Each
pole contributes at most $2/\delta$ to $\ell(\omega)$, so
\begin{equation}
\chi(\omega)K\chi(\omega)^\dagger\preceq\ell(\omega)\,\Gamma\preceq\frac{2n}{\delta}\,\Gamma .
\label{eq:Sspec}
\end{equation}
The estimate also holds for singular $\Gamma\succeq0$. Let $L$ solve
$AL+LA^\dagger=-\openone$. Stability gives $L\succ0$. Apply
Eq.~\eqref{eq:Sspec} to $\Gamma+\epsilon L$ and $K+\epsilon\openone$, then
take $\epsilon\to0^+$.

Taking $K=\Call^\dagger\Call$ and $\Gamma=\openone+2P$ as in
Eq.~\eqref{eq:SSigma}, we obtain $f(\omega)\leq(8n/\delta)\VarGa$. When
$\kappa_i=0$, all outputs are accessible and $G_{\rm lin}\leq n$, even in the
presence of gain.

For a passive network, this bound has a direct interpretation in terms of
delay. Write $C=C_L$. The scattering matrix $S=\openone-C\chi C^\dagger$ is
unitary, and $\chi^{-1}+\chi^{-\dagger}=C^\dagger C$ implies $S^\dagger
C\chi=-C\chi^\dagger$. Using $\partial_\omega\chi=i\chi^2$, we obtain the
Wigner--Smith time-delay matrix~\cite{Wigner1955,Smith1960},
\begin{equation}
Q=-iS^\dagger\partial_\omega S=(\chi C^\dagger)^\dagger\chi C^\dagger ,\qquad \tr Q=\ell(\omega)\le\frac{2n}\delta .
\end{equation}
Its largest eigenvalue $\tau_{\rm W}=\lVert\chi C^\dagger\rVert^2$ is the
longest dwell time. The largest displacement information rate per unit
$\VarGa$ is $4\tau_{\rm W}$, so the maximum normalized information is
$\delta\tau_{\rm W}/2$. The optimal signal direction follows the intracavity
field of the most delayed input channel~\cite{Bouchet2021}.

The trace reaches $2n/\delta$ when all poles coincide at the floor on
resonance. If $C$ has rank one, a single channel carries this entire delay.
The resulting device is an all-pass
filter~\cite{Texier2016,Rotter2017,Borwein1996,Ninness1997}. It returns all
incident power at every frequency while changing the phase of the field.

\subsection{Networks with internal loss}
\label{sec:lossy}

For $\kappa_i>0$, some information leaves through the internal baths. To bound
the part we can measure, we use the scattering matrix of all external ports.
Let $C_{\rm m}$ contain the rows of $C$ corresponding to the monitored ports,
each with detection efficiency $\eta$. A coherent probe leaves the output
fluctuations in vacuum. The measured QFI rate is therefore
\begin{equation}
\frac{\dot F}{\VarGa}=4\eta\,\frac{\lVert C_{\rm m}\chi v\rVert^2}{\lVert v\rVert^2}\le4\eta\,\lVert C\chi\rVert^2 ,
\label{eq:Spassive}
\end{equation}
where $\lVert C\chi\rVert$ is the spectral norm. To evaluate this norm, we
expand $SS^\dagger$,
\begin{equation} SS^\dagger=\openone-C\chi C^\dagger-C\chi^\dagger C^\dagger+C\chi\,(C^\dagger C)\,\chi^\dagger C^\dagger . \end{equation}
Substituting $C^\dagger C=\chi^{-1}+\chi^{-\dagger}-\kappa_i\openone$ into the
last term cancels the two terms linear in the response. This gives the energy
balance
\begin{equation}
\openone-SS^\dagger=\kappa_i\,C\chi\chi^\dagger C^\dagger .
\label{eq:Sbalance}
\end{equation}

For a unit input $x$, the external ports return a power fraction $\lVert
Sx\rVert^2$. Its minimum is $s_{\min}^2$, where $s_{\min}$ is the smallest
singular value of $S$. The largest absorbed fraction is therefore
$1-s_{\min}^2$. Equation~\eqref{eq:Sbalance} relates this fraction to the
signal readout,
\begin{equation}
\lVert C\chi\rVert^2=\frac{1-s_{\min}^2}{\kappa_i},
\label{eq:Ssmin}
\end{equation}
so complete absorption of one input would allow the information rate per unit
variance to reach $4/\kappa_i$ with ideal detection~\cite{Gorecki2025}. We now
show why a finite network cannot absorb an input completely when
$0<\kappa_i<\delta$.

Passivity ensures that all singular values of $S$ are at most unity,
so their product satisfies $|\det S|\leq s_{\min}$. To express this
lower bound in terms of the network poles, we use
$\det(\openone-XY)=\det(\openone-YX)$, which gives $\det S=\det(-i\omega-A-C^\dagger C)/\det(-i\omega-A)$. Since
$-A-C^\dagger C=A^\dagger+\kappa_i\openone$ has eigenvalues
$\bar\lambda_k+\kappa_i$, we obtain
\begin{equation}
s_{\min}\ge|\det S(\omega)|=\prod_{k=1}^n\left|1-\frac{\kappa_i}{\delta_k-i(\omega+\nu_k)}\right| .
\label{eq:Sdet}
\end{equation}
This product is the modulus of the lossless scattering determinant evaluated a
distance $\kappa_i/2$ from the real-frequency axis. Combining
Eqs.~\eqref{eq:Spassive}--\eqref{eq:Sdet} at $\omega=0$ gives
\begin{equation}
\frac{\dot F}{\VarGa}\le\frac{4\eta}{\kappa_i}\Bigl[1-\prod_{k=1}^n\Bigl|1-\frac{\kappa_i}{\delta_k-i\nu_k}\Bigr|^2\Bigr]
\le\frac{4\eta}{\kappa_i}\bigl(1-\rho^{2n}\bigr),\qquad\rho=\max\Bigl(0,1-\frac{\kappa_i}{\delta}\Bigr).
\label{eq:Sbound}
\end{equation}

To see the second inequality, consider one squared factor,
$[(\delta_k-\kappa_i)^2+\nu_k^2]/(\delta_k^2+\nu_k^2)$. Passivity implies
$\delta_k\geq\kappa_i/2$, so the factor is smallest at $\nu_k=0$. There it
equals $(1-\kappa_i/\delta_k)^2$, which is at least $\rho^2$ for
$\delta_k\geq\delta$. A sinusoidal signal replaces $\nu_k$ by
$\nu_k\pm\omega_0$ at the two sidebands. The same bound holds at each
sideband.

For $\eta=1$, Eq.~\eqref{eq:Sbound} gives Eq.~(4) of the Letter for passive
networks, with $G_n^\star=\delta(1-\rho^{2n})/(2\kappa_i)$. If the internal
loss rates differ, we can treat the excess above the smallest rate as
additional unmonitored loss ports. The bound then holds with $\kappa_i$ equal
to the smallest rate.

The optimal single cavity operates at the pole floor for $0<\kappa_i<\delta$
and at critical coupling for $\kappa_i\geq\delta$ [Eq.~\eqref{eq:Sonecavity}].
Dividing the $n$-mode bound by this single-cavity optimum gives
\begin{equation}
R_n=\frac{1-\rho^{2n}}{1-\rho^2}=\sum_{k=0}^{n-1}\rho^{2k},
\label{eq:SRn}
\end{equation}
which approaches $n$ as $\kappa_i\to0$ and equals one for
$\kappa_i\geq\delta$. Section~\ref{sec:design} constructs a passive network
that attains $R_n$.

\section{Optimal network design}
\label{sec:design}

For $n\geq2$ and $0<\kappa_i<\delta$, we show that a passive network
can attain the bound in Eq.~\eqref{eq:Sbound} under ideal detection
only if its drift matrix has an exceptional point of order $n$ (EP$_n$).

\subsection{Optimality conditions and exceptional point}
\label{sec:optimal}

Each factor in the product in Eq.~\eqref{eq:Sbound} is at least $\rho^2$. To
attain the bound, every factor must equal $\rho^2$. Thus all poles lie at
$-\delta$ and all resonances coincide with the probe frequency.

Equality also requires $|\det S|=s_{\min}=\rho^n>0$. Since the determinant
modulus is the product of the singular values, all the other singular values
must equal one. It follows that $\openone-SS^\dagger$ has rank one. By
Eq.~\eqref{eq:Sbalance}, $C$ also has rank one because $\chi$ is invertible.
We can therefore write $C=uc^\dagger$, where $u$ is a unit vector in the space
of external ports and $c$ is a vector in the space of resonator modes.

This single channel must couple to every eigenvector of $A$. If a normalized
eigenvector $\phi$ satisfied $c^\dagger\phi=0$, then
$2\,\mathrm{Re}\,\lambda=\phi^\dagger(A+A^\dagger)\phi=-\kappa_i$. Its
amplitude would decay at $\kappa_i/2$, below the pole floor. Two independent
eigenvectors at $-\delta$ would have a linear combination that decouples in
just this way. Hence $A$ has only one independent eigenvector and is similar
to a single Jordan block. Equality in the bound therefore requires an EP$_n$.

Since the output displacement is proportional to $C\chi v=u(c^\dagger\chi v)$,
the readout must collect channel $u$. At fixed $\lVert v\rVert$, the
response $|c^\dagger\chi v|$ is largest when $v$ is parallel to $\chi^\dagger
c$. We call the signal \emph{matched} when $V\psi$ is a nonzero multiple of
this time-reversed field. Matching depends on both the signal profile $V$ and
the field $\psi$ produced by the probe.

\subsection{Resonator couplings}
\label{sec:couplings}

We first choose a mode basis in which only the first resonator couples to
the external port. Taking $c/\lVert c\rVert$ as the first basis vector gives
an external coupling rate $\kappa_e=\lVert c\rVert^2$. Since $H$ is Hermitian,
we can complete this vector to an orthonormal basis in which $H$ is
tridiagonal. The resulting chain has detunings $\omega_m$
and couplings $J_m$ between resonators $m$ and $m+1$. None of the couplings
can vanish, since a break in the chain would isolate some modes from the port.
We choose the mode phases so that all $J_m$ are positive.

The pole positions fix the characteristic polynomial,
$\det(s\openone-A)=(s+\delta)^n$. We use this polynomial to recover the
loading, detunings and couplings. Let $x=s+\kappa_i/2$ and
$\delta_0=\delta-\kappa_i/2$. The loading enters only the first diagonal
element. Expanding the determinant in that element gives
\begin{equation}
p_n(x)+\frac{\kappa_e}2\,q_{n-1}(x)=(x+\delta_0)^n ,
\label{eq:Scharpoly}
\end{equation}
where $p_n=\det(x\openone+iH)$ is the determinant for the chain without
external loading. Removing the first resonator from that chain gives the
determinant $q_{n-1}$.

For imaginary $x$, the matrix $x\openone+iH$ is $i$ times a Hermitian matrix.
Thus $p_n/i^n$ is real and $q_{n-1}/i^n$ is imaginary. The real and imaginary
parts of Eq.~\eqref{eq:Scharpoly} divided by $i^n$ determine the two
polynomials separately. Since the resulting identities hold on the entire
imaginary axis, they hold for every $x$,
\begin{equation}
p_n=\tfrac12\bigl[(x+\delta_0)^n+(x-\delta_0)^n\bigr],\qquad
\frac{\kappa_e}2\,q_{n-1}=\tfrac12\bigl[(x+\delta_0)^n-(x-\delta_0)^n\bigr].
\label{eq:Sparity}
\end{equation}
The leading term on the right of the second identity is $n\delta_0x^{n-1}$.
Since $q_{n-1}$ is monic, the loading is $\kappa_e=2n\delta_0$.

We next extract the resonator parameters from $p_n/q_{n-1}$. Expanding the
determinant along the first row and repeating the expansion for each shorter
chain gives the continued fraction
\begin{equation}
\frac{p_n}{q_{n-1}}=x+i\omega_1+\cfrac{J_1^2}{x+i\omega_2+\cfrac{J_2^2}{x+i\omega_3+\cdots}} ,
\label{eq:Scf}
\end{equation}
whose coefficients are uniquely determined by the ratio. The constant term at
each step fixes a detuning, and the leading term of the remainder fixes the
next squared coupling.

To evaluate these coefficients, set $z=\delta_0/x$ and
$\tau(z)=\tanh(n\,\mathrm{artanh}\,z)$. Equation~\eqref{eq:Sparity} gives
$p_n/q_{n-1}=n\delta_0/\tau(z)$. The identity $(1-z^2)\tau'=n(1-\tau^2)$ lets
us generate the continued fraction recursively. Write $\tau=nz/W_1$, so that
$p_n/q_{n-1}=xW_1$ and $W_1(0)=1$. Define $W_2,\ldots,W_n$ in turn by
\begin{equation}
W_m=2m-1+\frac{(n^2-m^2)z^2}{W_{m+1}},\qquad1\le m<n .
\label{eq:SWm}
\end{equation}
Substituting $\tau=nz/W_1$ into its differential equation gives the following
relation for $m=1$. Substituting Eq.~\eqref{eq:SWm} at each step gives the
same relation for $m+1$. We obtain
\begin{equation}
z(1-z^2)W_m'=(2m-1-z^2)W_m-W_m^2+\bigl[n^2-(m-1)^2\bigr]z^2,\qquad W_m(0)=2m-1,
\label{eq:SRiccati}
\end{equation}
for $1\leq m\leq n$.

To verify the initial values, suppose $W_m(0)=2m-1$. In the power series for
$W_m$, the coefficient of $z^k$ enters Eq.~\eqref{eq:SRiccati} with the
nonzero factor $k+2m-1$. The equation therefore determines the coefficients
successively. The linear term vanishes and
$W_m=2m-1+(n^2-m^2)z^2/(2m+1)+\cdots$. For $m<n$, comparison with
Eq.~\eqref{eq:SWm} gives $W_{m+1}(0)=2m+1$. At $m=n$ the unique analytic
solution is the constant $W_n=2n-1$, which terminates the fraction.

Returning to the frequency variable, set $w_m=xW_m/(2m-1)$. Since
$xz^2=\delta_0^2/x$, Eq.~\eqref{eq:SWm} becomes
\begin{equation}
w_m=x+\frac{\delta_0^2(n^2-m^2)}{4m^2-1}\,\frac1{w_{m+1}},\qquad w_1=\frac{p_n}{q_{n-1}},\qquad w_n=x .
\end{equation}
Comparison with Eq.~\eqref{eq:Scf} shows that every $\omega_m$ vanishes. All
resonators are tuned to the probe, and the couplings and loading are
\begin{equation}
J_m=\delta_0\Bigl(\frac{n^2-m^2}{4m^2-1}\Bigr)^{1/2}\ \ (1\le m<n),\qquad\kappa_e=2n\delta_0 .
\label{eq:Schain}
\end{equation}
These are the parameters of Fig.~1(a) of the Letter.

Conversely, the chain in Eq.~\eqref{eq:Schain} has one external channel and
all its poles at $-\delta$. On resonance, its reflection amplitude has modulus
$\rho^n$. Equation~\eqref{eq:Ssmin} gives $\lVert
C\chi\rVert^2=(1-\rho^{2n})/\kappa_i$, so a matched signal attains the bound.
For $n=2$, $J_1=\delta_0$ and $\kappa_e=4\delta_0$. The matrix
$A+\delta\openone$ has diagonal entries $-\delta_0,\delta_0$ and off-diagonal
entries $-i\delta_0$. Its square vanishes, as required for an EP$_2$.

In the lossless limit $\delta_0=\delta$,
the same chain concentrates the maximum delay $2n/\delta$ in its single
channel and reaches $G_{\rm lin}=n$. In this limit, the rank-one coupling
also maximizes the spectral response strength of passive full-order EPs at
fixed decay rate~\cite{WiersigPRR2026}.

\subsection{Matched signal and cascaded realization}
\label{sec:realizations}

The alternating shift $V=D$, with $D=\mathrm{diag}(1,-1,1,\ldots)$, matches
the reciprocal chain. Multiplying $A$ on both sides by $D$ reverses every
coupling sign, so $DAD=\bar A$. Only the first resonator couples to the port.
We can therefore choose $c$ real with $Dc=c$. On resonance the probe produces
$\psi\propto\chi c$. Since $\chi$ is symmetric, $D\chi c=\bar\chi
c=\chi^\dagger c$. Thus the alternating shift maps the driven field to the
time-reversed field required for optimal readout.

When no modes are hidden from the port, the frequency-dependent reflection
amplitude determines the realization up to a unitary change of mode
basis~\cite{Livsic1973}. In a different mode basis, the same network takes
the form of a cascade of identical cavities coupled to a
one-way waveguide~\cite{Gardiner1993,Carmichael1993,Lodahl2017}, or rings
coupled to a common bus~\cite{Heebner2002}. In this basis the drift and
external coupling are
\begin{equation}
A_{jj}=-\delta,\qquad A_{jk}=-2\delta_0\ \ (j>k),\qquad A_{jk}=0\ \ (j<k),\qquad C=\sqrt{2\delta_0}\,(1,\dots,1).
\label{eq:Scascade}
\end{equation}
The cascade satisfies $A+A^\dagger=-C^\dagger C-\kappa_i\openone$, has one
external channel and has all poles at $-\delta$. It therefore realizes the
same optimal drift. On resonance, each cavity multiplies the incident
amplitude by $-\rho$. After $n$ stages the amplitude factor is $(-\rho)^n$ and
the remaining power fraction is $\rho^{2n}$.

The matched signal depends on the realization. In the cascade the driven field
at stage $k$ is proportional to $(-\rho)^{k-1}$ and the time-reversed field to
$(-\rho)^{n-k}$. For $0<\rho<1$, a diagonal shift with
$V_{kk}\propto\rho^{-2k}$ maps one field to the other up to an overall factor.
This shift attains the bound per unit $\VarGa$. At fixed $\lVert V\rVert$, however, this profile gives $\lVert
V\psi\rVert<\lVert V\rVert\,\lVert\psi\rVert$ for $n\geq2$.
This distinction matters when we compare sensors at fixed stored photon number
or incident flux.

\section{Incident-flux bound and nonclassical probes}
\label{sec:resindep}

At fixed incident flux, the network determines both how many photons enter the
resonators and how efficiently the signal reaches the detector. These two
effects give the two factors of $R_n$ in the coherent-probe advantage.

\subsection{Coherent probes}
\label{sec:fixedflux}

For a passive network, $\VarGa=\lVert V\psi\rVert^2\leq\lVert V\rVert^2N_{\rm
coh}$, where $N_{\rm coh}=\lVert\psi\rVert^2$ is the stored photon number.
Thus multiplying the right-hand side of Eq.~\eqref{eq:Sbound} by $\lVert
V\rVert^2$ gives a bound on $\dot F/N_{\rm coh}$. The alternating shift on the
chain preserves the norm of $\psi$ and attains this bound.

To count incident photons, we also need the input form of the energy balance,
$\openone-S^\dagger S=\kappa_i(\chi C^\dagger)^\dagger\chi C^\dagger$. Since
$S^\dagger S$ and $SS^\dagger$ have the same eigenvalues,
Eq.~\eqref{eq:Sbalance} gives
\begin{equation}
\lVert\chi C^\dagger\rVert^2=\lVert C\chi\rVert^2\le\frac{1-\rho^{2n}}{\kappa_i}.
\label{eq:Sinput}
\end{equation}
The first norm describes how efficiently the probe builds up the intracavity
field. The second describes how efficiently a displacement of that field
reaches the external ports. For an incident amplitude $\alpha_{\rm in}$ of
flux $\Phi=\lVert\alpha_{\rm in}\rVert^2$, the stationary field is $\psi=-\chi
C^\dagger\alpha_{\rm in}$. Applying both bounds to $\dot F=4\eta\lVert C_{\rm
m}\chi V\chi C^\dagger\alpha_{\rm in}\rVert^2$ gives
\begin{equation}
\frac{\dot F}{\Phi}\le4\eta\lVert V\rVert^2\Bigl[\frac{1-\rho^{2n}}{\kappa_i}\Bigr]^2 ,
\label{eq:Sflux}
\end{equation}
which is Eq.~(7) of the Letter. The optimal single cavity attains the
right-hand side with $n=1$. The advantage at fixed flux is therefore $R_n^2$,
tending to $n^2$ as $\kappa_i\to0$.

For $0<\kappa_i<\delta$ and $\eta>0$, equality requires the network of
Sec.~\ref{sec:optimal}. We must drive and collect the coupled channel $u$ and
have $(V/\lVert V\rVert)\chi c=e^{i\phi}\chi^\dagger c$ for some real $\phi$.
The alternating shift on the chain satisfies this condition.

A uniform shift can also be matched if we prepare the time-reversed field
directly (see Ref.~\cite{BaiQ2026} for related work on local driving).
Drive each resonator through a separate unmonitored line of rate
$\kappa_d$. The drift becomes $A_d=A-(\kappa_d/2)\openone$, so all poles shift
together and the EP survives. With $\chi_d=(-A_d)^{-1}$, drive amplitudes
proportional to $\chi_d^{-1}\chi_d^\dagger c$ produce a field proportional to
$\chi_d^\dagger c$, as required for $V=\openone$.

At fixed $\VarGa$, the additional loss through these lines reduces the
advantage relative to $R_n$ by an amount of order $\kappa_d/\kappa_i$.
The reduction stays below $0.5\%$ for
$\kappa_d=10^{-3}\delta$, $n\leq6$, and $0.1\leq\kappa_i/\delta\leq0.8$. At
fixed incident flux through the auxiliary lines, however, the stored photon
number vanishes linearly with $\kappa_d$. In this limit a single cavity
performs better.

\subsection{Nonclassical probes}
\label{sec:probes}

For $\kappa_i>0$, we now allow any incident state with mean photon number $\bar
N$, arbitrary temporal shape, and possible entanglement with auxiliary quantum systems that
bypass the network. All unused inputs are in vacuum. At each frequency the
monitored transmission matrix is $T=\sqrt\eta\,S_{\rm m}$, where $S_{\rm m}$
contains the monitored rows of $S$. Uncoupled channels carry no signal and can
be treated as auxiliary quantum systems. On the coupled channels, Eq.~\eqref{eq:Sbalance} and
its input counterpart make both $\openone-TT^\dagger$ and $\openone-T^\dagger
T$ positive definite.

To bound the detected QFI, we construct a purification of the output
state~\cite{Escher2011,Demkowicz2012}. After purifying the incident state
if necessary, we represent the optical channel by an isometry $U$
with monitored block $T$ and discarded block $Y\mathcal R$, where $\mathcal
R=(\openone-T^\dagger T)^{1/2}$. A unitary $Y$ acting only on discarded modes
leaves the detected state unchanged.

We use this freedom to choose $Y$ so that $U^\dagger\dot U=0$, where a dot
on a matrix denotes differentiation with respect to $\theta$. Equivalently, $T^\dagger\dot T+\mathcal
RY^\dagger\partial_\theta(Y\mathcal R)=0$. Differentiating $T^\dagger
T+\mathcal R^2=\openone$ shows that the required $Y^\dagger\dot Y$ is
anti-Hermitian, so this choice is possible. The discarded block of $\dot U$ is
then $-Y\mathcal R^{-1}T^\dagger\dot T$. Combining the two blocks gives
\begin{equation}
\dot U^\dagger\dot U=\dot T^\dagger\bigl[\openone+T(\openone-T^\dagger T)^{-1}T^\dagger\bigr]\dot T=\dot T^\dagger(\openone-TT^\dagger)^{-1}\dot T .
\label{eq:SUdot}
\end{equation}

The Hermitian matrix $K=i(\dot UU^\dagger-U\dot U^\dagger)$ satisfies
$KU=i\dot U$. A single photon in mode $\varphi$ therefore evolves as
$\partial_\theta(U\varphi)=-iKU\varphi$. For many photons the generator is
$\hat K=\sum_{jk}b_j^\dagger K_{jk}b_k$, where $b_j$ annihilates an output
photon.

Since the purified QFI is bounded by $4\langle\hat K^2\rangle$, we first
evaluate this second moment in a sector of fixed photon number. Normal
ordering $\hat K^2$ gives
\begin{equation}
\langle\hat K^2\rangle=\sum_{jk}(K^2)_{jk}\langle b_j^\dagger b_k\rangle+\sum_{jklm}K_{jl}K_{km}\langle b_j^\dagger b_k^\dagger b_lb_m\rangle .
\end{equation}
All photons coupled to the sensor occupy output modes in the range of $U$.
Since $U^\dagger KU=0$, the second sum vanishes. In the first sum, $U^\dagger
K^2U=\dot U^\dagger\dot U$, so each photon contributes at most
$\sup_\omega\lVert\dot U(\omega)\rVert^2$. The generator preserves photon
number. Summing over sectors thus requires only a finite mean photon number
and gives
\begin{equation}
F_Q\le4\bar N\sup_\omega\lVert\dot U(\omega)\rVert^2 .
\label{eq:SFQ}
\end{equation}

To express Eq.~\eqref{eq:SFQ} in terms of the network response, we use
$\dot S=iC\chi V\chi C^\dagger$ for a static signal. Substitution into
Eq.~\eqref{eq:SUdot} then gives
\begin{equation}
\lVert\dot U\rVert^2\le\eta\,\bigl\lVert(\openone-\eta S_{\rm m}S_{\rm m}^\dagger)^{-1/2}C_{\rm m}\chi\bigr\rVert^2\,\lVert V\rVert^2\,
\lVert\chi C^\dagger\rVert^2 .
\end{equation}
By Eq.~\eqref{eq:Sbalance}, the first squared norm is the largest value of
$(1-t)/[\kappa_i(1-\eta t)]$ over the eigenvalues $t$ of $S_{\rm m}S_{\rm
m}^\dagger$. This function is nonincreasing in $t$. Since $S_{\rm m}S_{\rm
m}^\dagger$ is a principal submatrix of $SS^\dagger$, we have $t\geq
s_{\min}^2\geq\rho^{2n}$ at every real frequency. Applying
Eq.~\eqref{eq:Sinput} to the last norm gives
\begin{equation}
\frac{F_Q}{\bar N}\le\frac{4\eta\lVert V\rVert^2}{\kappa_i^2}\,\frac{(1-\rho^{2n})^2}{1-\eta\rho^{2n}} .
\label{eq:SQ}
\end{equation}
For $\eta\rho^{2n}>0$, this bound exceeds the coherent-probe bound by a
factor of $1/(1-\eta\rho^{2n})$. To quantify the advantage over a single
cavity, we optimize the probe in both sensors. The optimal single cavity
operates at the pole floor for $\kappa_i<\delta$ and at critical coupling
for $\kappa_i\geq\delta$. The resulting advantage is
$R_n^2(1-\eta\rho^2)/(1-\eta\rho^{2n})$, which reduces to $R_n$ at unit
detection efficiency.

To approach Eq.~\eqref{eq:SQ} for $0<\kappa_i<\delta$, drive the reciprocal
EP$_n$ chain on resonance and apply alternating shifts of equal magnitude. The reflection amplitude $S=(-\rho)^n$ is real and $\dot S$ is
imaginary, with $|\dot S|=(1-\rho^{2n})\lVert V\rVert/\kappa_i$. The signal
therefore shifts the phase of a mode detected with probability
$\eta\rho^{2n}$. For a probe with $N_d$ coherent photons and phase-quadrature
noise reduced by a factor $e^{-2\xi}$~\cite{Caves1981}, homodyne detection
gives
\begin{equation}
F=\frac{4\eta N_d|\dot S|^2}{1-\eta\rho^{2n}(1-e^{-2\xi})},\qquad\bar N=N_d+\sinh^2\xi ,
\end{equation}
which approaches the bound when $1\ll\sinh^2\xi\ll\bar N$. For
$\kappa_i\geq\delta$, a coherent probe already attains the bound at critical
coupling.

In the regime $0<\kappa_i<\delta$, a fixed network can reach the optimum as
the probe energy increases only if $s_{\min}=\rho^n$ at the operating
frequency. By Sec.~\ref{sec:optimal}, this requires an EP$_n$ for $n\geq2$.
Nearby networks with split poles can come arbitrarily close. For a prescribed
nonclassical state, a different network may perform better.

\section{Precision bound for networks with gain}
\label{sec:gain}

Phase-preserving gain can increase the displacement of the output fields. It
also increases the fluctuations that enter $\VarGa$. We show that the
displacement information per unit $\VarGa$ obeys Eq.~(4) of the Letter and
quantify the reduction due to noise in the signal mode. For
$0<\kappa_i<\delta$, only a passive network can attain the optimum.

\subsection{Displacement information and the noise added by gain}
\label{sec:active}

When an amplifier returns more signal power than it receives, its external
scattering matrix has at least one singular value greater than unity. To recover the determinant
argument of Sec.~\ref{sec:lossy}, we first express the information in terms of
the output noise. We then use the noise of a reference network to construct a
contraction with a known determinant.

Stack the external couplings as $C=(C_L;C_G)$ and set $\mathcal
J=\mathrm{diag}(\openone,-\openone)$. At zero frequency, $\chi=(-A)^{-1}$ and
$S_e=\openone-C\chi C^\dagger\mathcal J$. The external noise matrix is
$N_e=S_eS_e^\dagger+\kappa_iC\chi\chi^\dagger C^\dagger$. The second term
comes from vacuum fluctuations entering through the internal baths. The
displacement QFI rate is
\begin{equation}
\dot F_{\rm lin}=4v^\dagger \chi^\dagger C^\dagger N_e^{-1}C\chi v .
\label{eq:SFlin}
\end{equation}

For $\kappa_i>0$, let $Z=\sqrt{\kappa_i}\,N_e^{-1/2}C\chi$. The internal noise
contribution alone implies $ZZ^\dagger\preceq\openone$, hence $Z^\dagger
Z\preceq\openone$. It follows that
\begin{equation}
\dot F_{\rm lin}\le\frac{4\lVert v\rVert^2}{\kappa_i}\le\frac{4\,\VarGa}{\kappa_i}
\label{eq:Shigh}
\end{equation}
for any network in our model~\cite{Geng2022}. Physically, a displacement of
the internal bath inputs can reproduce the signal in the external outputs. The
first bound is the information in this equivalent displacement. For
$\kappa_i\geq\delta$, the second bound gives Eq.~(4) of the Letter.

\textit{Information lost to the internal baths.}---For $0<\kappa_i<\delta$, we
need a sharper bound. Measure rates in units of $\delta$ and write
$r=\kappa_i/\delta$, $q=(1-r)^{2n}$, and $c=1-q$. Since every pole decays at a
rate of at least $1>r$, $R=A+r\openone$ is invertible. The identity
$A+A^\dagger=-C^\dagger\mathcal JC-r\openone$ gives
$S_e^{-1}C\chi=C(R^\dagger)^{-1}$. Set $B=\sqrt r\,S_e^{-1}C\chi$. Then
$N_e=S_e(\openone+BB^\dagger)S_e^\dagger$. Using
$\openone-B^\dagger(\openone+BB^\dagger)^{-1}B=(\openone+B^\dagger B)^{-1}$
gives
\begin{equation}
\openone-r\chi^\dagger C^\dagger N_e^{-1}C\chi=\bigl[\openone+rR^{-1}(K_L+K_G)(R^\dagger)^{-1}\bigr]^{-1}=M,\qquad
M=R^\dagger(AA^\dagger+2rK_G)^{-1}R ,
\label{eq:SM}
\end{equation}
where the last expression follows from $RR^\dagger=AA^\dagger-rK_L+rK_G$.

We now have $\dot F_{\rm lin}=4v^\dagger(\openone-M)v/r$. Thus $v^\dagger
Mv/\lVert v\rVert^2$ is the fraction of the equivalent bath displacement
information that the external ports cannot access. Although gain can reduce
this fraction, it also contributes $2v^\dagger Pv$ to the generator variance. Accounting
for both effects, Eq.~(4) of the Letter is equivalent to
\begin{equation}
M+2cP\succeq q\openone .
\label{eq:Sgainineq}
\end{equation}

For one resonant mode at the floor, $A=-1$. A gain rate $g$ gives $P=g/2$ and
$M=q/(1+2rg)$, with $q=(1-r)^2$ and $c=r(2-r)$. The difference between the two
sides of Eq.~\eqref{eq:Sgainineq} is $rg[2-r-2q/(1+2rg)]\geq0$ because
$2(1-r)^2\leq2-r$. The increase in the noise term more than offsets the
reduction in $M$ for $g>0$.

\textit{A reference network without internal loss.}---For several modes, $M$
and $P$ can have a nonzero commutator. To compare them, remove the internal loss while
keeping all other couplings fixed. The reference drift $E=A+(r/2)\openone$ is
stable since its poles decay at rates of at least $1-r/2$. Its noise
occupation matrix is
\begin{equation}
P_0=\int_0^\infty e^{Et}K_Ge^{E^\dagger t}\,\dd t=\int_0^\infty e^{rt}\,e^{At}K_Ge^{A^\dagger t}\,\dd t .
\label{eq:SPbar}
\end{equation}
With $\Sigma=\openone+2P_0$, Eq.~\eqref{eq:SSigma} gives $E\Sigma+\Sigma
E^\dagger=-(K_L+K_G)$. Substituting for $E$, multiplying by $rA^{-1}$ on the
left and $(A^\dagger)^{-1}$ on the right, and using $A^{-1}R=\openone+rA^{-1}$
gives
\begin{equation}
(A^{-1}R)\,\Sigma\,(A^{-1}R)^\dagger=\Sigma-rA^{-1}(K_L+K_G)(A^\dagger)^{-1}\preceq\Sigma .
\label{eq:Sweighted}
\end{equation}

Thus $\Sigma^{-1/2}A^{-1}R\,\Sigma^{1/2}$ is a contraction. The weighting
leaves the determinant unchanged. Each pole satisfies
$|1+r/\lambda_k|\geq1-r$, so $|\det(A^{-1}R)|^2\geq q$. As in
Sec.~\ref{sec:lossy}, every singular value of the contraction is at least the
modulus of its determinant. Hence $(A^{-1}R)\Sigma(A^{-1}R)^\dagger\succeq
q\Sigma$. Multiplying this inequality and Eq.~\eqref{eq:Sweighted} by
$R^{-1}A$ on the left and its adjoint on the right yields
\begin{equation}
\Sigma+rR^{-1}(K_L+K_G)(R^\dagger)^{-1}=(R^{-1}A)\,\Sigma\,(R^{-1}A)^\dagger\preceq\frac{\Sigma}{q} .
\end{equation}
The second term on the left equals $M^{-1}-\openone$ by Eq.~\eqref{eq:SM}.
Therefore
\begin{equation}
M^{-1}\preceq\openone+\frac cq\,\Sigma=\frac{\openone+2cP_0}{q} .
\label{eq:SMinv}
\end{equation}

\textit{Comparing the two noise occupations.}---Equation~\eqref{eq:SMinv}
bounds $M^{-1}$ in terms of the reference occupation matrix $P_0$, whereas
the inequality we seek to prove, Eq.~\eqref{eq:Sgainineq}, involves $P$.
We therefore need to bound the increase in noise caused by removing internal
loss. To this end, take any vector $x$ and define
$f(t)=C_Ge^{A^\dagger t}x$ for $t\geq0$, with $f(t)=0$ otherwise.
Equations~\eqref{eq:SP} and \eqref{eq:SPbar} express $x^\dagger Px$ and
$x^\dagger P_0x$ as the integrals of $\lVert f(t)\rVert^2$ and $e^{rt}\lVert
f(t)\rVert^2$, respectively.

The Laplace transform $F(s)$ of $f$ can have poles only at $\bar\lambda_k$.
Reflect these poles across the imaginary axis with the all-pass product
\begin{equation}
F_-(s)=F(s)\prod_{k=1}^n\frac{s-\bar\lambda_k}{s+\lambda_k} .
\end{equation}
On the imaginary axis, $\lVert F_-\rVert=\lVert F\rVert$. All poles of $F_-$
lie in the right half-plane, so its bilateral inverse transform $f_-$ vanishes
for $t>0$. By Parseval's theorem its energy is $x^\dagger Px$. Weighting by
$e^{rt}$ can only decrease this energy because $t\leq0$ on its support.

On the line $\mathrm{Re}\,s=-r/2$, the frequency integrals of $\lVert
F\rVert^2$ and $\lVert F_-\rVert^2$ with measure $\dd\omega/(2\pi)$ give the
corresponding weighted energies. Each factor in the product has modulus at
least $(\delta_k-r/2)/(\delta_k+r/2)$ on this line. Since $\delta_k\geq1$ and
$x$ was arbitrary, we obtain
\begin{equation}
P_0\preceq\Bigl(\frac{1+r/2}{1-r/2}\Bigr)^{2n}P\preceq\frac Pq ,
\label{eq:SPbarP}
\end{equation}
where the last inequality uses $(1+r/2)(1-r)<1-r/2$. Substitution in
Eq.~\eqref{eq:SMinv} gives
\begin{equation}
q^2M^{-1}\preceq q\openone+2cP .
\label{eq:Sstrong}
\end{equation}
Inverting this inequality and using $q^2(q\openone+2cP)^{-1}\succeq
q\openone-2cP$ proves Eq.~\eqref{eq:Sgainineq}.

\textit{Noise in the signal mode.}---The mode $v^\dagger a/\lVert v\rVert$
contains $\bar n_v=v^\dagger Pv/\lVert v\rVert^2$ noise photons, so
$\VarGa=(1+2\bar n_v)\lVert v\rVert^2$. By Cauchy--Schwarz and
Eq.~\eqref{eq:Sstrong},
\[
v^\dagger Mv\geq\frac{\lVert v\rVert^4}{v^\dagger M^{-1}v}\geq\frac{q^2\lVert
v\rVert^2}{q+2c\bar n_v}.
\]
Substituting in $\dot F_{\rm lin}=4v^\dagger(\openone-M)v/r$, dividing by
$\VarGa$, and restoring physical units gives
\begin{equation}
\frac{\dot F_{\rm lin}}{\VarGa}\le\frac4{\kappa_i}\,\bigl(1-\rho^{2n}\bigr)\biggl[1+\frac{4(1-\rho^{2n})\,\bar n_v^2}{\rho^{2n}+2\bar n_v}\biggr]^{-1}
\label{eq:Sgain}
\end{equation}
for $0<\kappa_i<\delta$. In this expression, which gives Eq.~(6) of the
Letter, the prefactor is the passive bound, while the bracket quantifies
the reduction due to noise in the signal mode. For $\bar n_v>0$, the
reduction is strictly positive, and the last step of Eq.~\eqref{eq:SPbarP}
is strict along $v$. At fixed $\bar n_v$ the
reduction vanishes as $\kappa_i\to0$, consistent with Sec.~\ref{sec:lossless}.

\textit{When can the passive bound be attained?}---It remains to consider a
network with gain but $\bar n_v=0$. Equation~\eqref{eq:SP} then implies
$C_Ge^{A^\dagger t}v=0$ for all $t\geq0$. Hence $v,A^\dagger
v,(A^\dagger)^2v,\ldots$ span an $A^\dagger$-invariant subspace in the kernel
of $C_G$. Its dimension is $m<n$ because $C_G\neq0$.

For any $h$ in this subspace, completing the square in Eq.~\eqref{eq:SM} gives
$v^\dagger Mv\geq2\,\mathrm{Re}\,h^\dagger Rv-\lVert A^\dagger h\rVert^2$.
Maximizing the right-hand side over $h$ gives the same quadratic form as
Eq.~\eqref{eq:SM} for the drift compressed to this subspace. The compressed
network is passive, and invariance under $A^\dagger$ preserves the pole floor.
The passive bound therefore gives $v^\dagger Mv\geq\rho^{2m}\lVert
v\rVert^2>\rho^{2n}\lVert v\rVert^2$. Thus even gain that adds no noise to the
signal mode precludes equality in Eq.~(4) of the Letter for
$0<\kappa_i<\delta$.

Figure~2(b) of the Letter illustrates the bound for two and three modes with
$H$, $C_L$, and $C_G$ drawn from Gaussian ensembles.

The bound also applies to networks with unequal internal loss rates. In this
case, we take $\kappa_i$ to be the smallest rate and treat the excess loss
in each mode as unmonitored external loss, leaving both $A$ and $P$
unchanged.

\subsection{Gain at a fixed exceptional point}
\label{sec:fixedEP}

To isolate the effect of gain, we start from the optimal passive
two-resonator chain of Sec.~\ref{sec:design}. For $\kappa_i=1/2$ in units of
$\delta$, the optimal coupling and external loss rate are $J=3/4$ and
$\kappa_e=3$, respectively. Adding equal gain and loss rates $g$ to the
monitored resonator leaves the drift matrix, and hence the EP$_2$ at $-1$,
unchanged while increasing the intracavity fluctuations. The resulting
matrices are
\begin{equation}
A=\begin{pmatrix}-7/4&-3i/4\\-3i/4&-1/4\end{pmatrix},\qquad K_G=g\,e_1e_1^\dagger,\qquad K_L=(3+g)\,e_1e_1^\dagger .
\end{equation}
For the alternating
shift, $v\propto(1,3i)^{\rm T}$. Equations~\eqref{eq:SP} and \eqref{eq:SM}
give
\begin{equation}
\frac{\dot F_{\rm lin}}{4\lVert v\rVert^2}=\frac{5(2g+3)}{5g+8},\qquad\frac{\VarGa}{\lVert v\rVert^2}=1+\frac g4,\qquad
G_{\rm lin}=\frac{10(2g+3)}{(g+4)(5g+8)} .
\label{eq:Sfig2}
\end{equation}
At fixed $\lVert v\rVert$, the information increases with $g$ and approaches a
finite limit. The generator variance grows linearly, so $G_{\rm lin}$
decreases monotonically, as shown in Fig.~2(a) of the Letter. Substituting
$\bar n_v=g/8$ into Eq.~\eqref{eq:Sgain} gives a minimum reduction in
$G_{\rm lin}$ of about $16\%$ at $g=1$, relative to its passive value. The
corresponding reduction obtained from Eq.~\eqref{eq:Sfig2} is $18\%$.

\subsection{Stored photons, inefficient detection, and phase-sensitive gain}
\label{sec:outside}

\textit{Counting stored photons.}---Consider one resonant mode with $V=1$,
external loss $\kappa_e$, and gain $g$. Monitor both external ports and keep
$\delta=(\kappa_e+\kappa_i-g)/2$ fixed. Equation~\eqref{eq:SM} gives
\begin{equation}
\frac{\dot F_{\rm lin}}{\lVert v\rVert^2}=\frac4{\kappa_i}\Bigl[1-\frac{(\delta-\kappa_i)^2}{\delta^2+2\kappa_ig}\Bigr],\qquad P=\frac g{2\delta},
\label{eq:Sgainmode}
\end{equation}
where $\lVert v\rVert^2=|\psi|^2$ counts coherent photons. The total stored
photon number is $|\psi|^2+P$. To obtain the information per stored photon,
divide the first expression by $1+P/|\psi|^2$.

For example, at $\kappa_i=0.2\delta$ and $g=10\delta$, the information rate
per coherent photon is $2.18$ in units of $8/\delta$, compared with $1.48$ for
the passive EP$_2$ in Eq.~\eqref{eq:Sbound}. For $0<\kappa_i<\delta$,
increasing $g$ while driving strongly enough that $P/|\psi|^2\to0$ makes the
rate per stored photon approach $4/\kappa_i$. It can then exceed the passive
optimum for any given finite $n$ with unit-magnitude shifts. The same noise
enters $\VarGa=(1+2P)|\psi|^2$ multiplicatively, so the bound per unit
$\VarGa$ still holds. At fixed incident flux alone, increasing $g$ also
increases $\kappa_e$ and the stored photon number. The pump supplies the extra
energy, leaving the displacement information unbounded if pump power is
unrestricted.

\textit{Inefficient detection.}---Now let the signal act only on a passive
cavity at the floor. Place an ideal phase-preserving amplifier before the
detector and leave its gain port unmonitored. For power gain $g_{\rm a}$ the
output noise in vacuum units is $2g_{\rm a}-1$. The effective detection
efficiency at fixed $\eta>0$ is
\begin{equation}
\frac{\eta g_{\rm a}}{\eta(2g_{\rm a}-1)+1-\eta}\longrightarrow\frac12 ,
\end{equation}
which gives the usual $3$~dB penalty of a phase-preserving
amplifier~\cite{Caves1982}. For $0<\kappa_i\leq\delta$, the cavity with this
readout approaches $G_{\rm lin}=\tfrac12(1-\kappa_i/2\delta)$. A passive
EP$_2$ read out directly gives $\eta(1-\kappa_i/2\delta)(1+\rho^2)$.
Preamplification therefore wins for $\eta<1/[2(1+\rho^2)]$. Both arrangements
obey the ideal-detection bound.

\textit{Phase-sensitive amplification.}---To see how phase-sensitive gain
can exceed the bound derived for phase-preserving networks, consider a
resonant degenerate parametric amplifier (see Ref.~\cite{Blinova2026} for
related work on sensing near threshold). The two quadratures
decay at rates $\delta$ and $\delta+2\epsilon$, where $\epsilon$ is the
parametric drive and $\kappa_e+\kappa_i=2(\delta+\epsilon)$. A displacement of
the slow quadrature is generated by the squeezed quadrature, whose variance is
reduced by a factor $(\delta+\epsilon)/(\delta+2\epsilon)$. Including the
amplified output noise gives
\begin{equation}
G_{\rm lin}=\frac{\delta\,\kappa_e(\delta+2\epsilon)}{2(\delta+\epsilon)\bigl[(\kappa_e-\delta)^2+\kappa_e\kappa_i\bigr]} .
\label{eq:SDPA}
\end{equation}
At $\kappa_i=\delta$ and $\epsilon=0$, Eq.~\eqref{eq:SDPA} recovers the
passive optimum $G_{\rm lin}=1/2$. Increasing the parametric drive initially
raises $G_{\rm lin}$ above this value, reaching approximately $0.53$ at
$\epsilon\simeq0.13\delta$.

\section{Full quantum Fisher information}
\label{sec:fullqfi}

We return to the phase-preserving networks of Sec.~\ref{sec:active}, in which
the signal can change both the mean and the covariance of the output fields.
For Gaussian outputs, these changes give rise to the displacement and
covariance contributions to the QFI rate, $\dot F=\dot F_{\rm lin}+\dot
F_{\rm cov}$~\cite{Monras2013}, associated with $\hat G_1$ and $\hat G_2$ in
Eq.~\eqref{eq:Sparts}, respectively. Since their variances also add, $\dot
F/\VarG$ is a weighted average of $\dot F_{\rm lin}/\VarGa$ and $\dot
F_{\rm cov}/\VarGb$, with weights proportional to the respective variances
and zero-variance terms omitted.

Since Sec.~\ref{sec:active} already bounds the displacement contribution per
unit generator variance, establishing the same bound for the full QFI reduces
to bounding the covariance contribution. We prove this bound for all two-mode
networks and all full-order EPs. For more modes with split poles, the proof
covers weak and strong internal loss but leaves part of the intermediate
regime open.

\subsection{Purification of the output state}
\label{sec:cov}

\textit{A bound from internal loss.}---We first derive a bound on the full
QFI that holds for arbitrary coherent drive strength. For a fixed initial
state, the resonators, all output fields, and a reference that purifies the
initial state form a joint pure state. Since discarding part of this state
cannot increase the QFI, its QFI, given by four times the variance of the
accumulated generator $h_T=\int_0^T\hat G(t)\,\dd t$, provides an upper
bound on the QFI of the monitored fields. Although the initial stationary
state can depend on $\theta$, this dependence does not affect the long-time
rate in a stable network.

We can tighten the bound by applying a parameter-dependent unitary to the
discarded internal outputs. Such a unitary leaves the monitored state
unchanged. With its sign chosen to subtract a generator $Y$, the accessible
QFI is at most $4\,\mathrm{Var}(h_T-Y)$~\cite{Escher2011,Demkowicz2012}. We
choose $Y=\int_0^T b_{i,\rm out}^\dagger K b_{i,\rm out}\,\dd t$, where $K$ is
Hermitian and $b_{i,\rm out}=b_i+\sqrt{\kappa_i}\,a$. Only the internal fields
are discarded, so all external loss and gain ports may be monitored.

For $\kappa_i>0$, taking $K=V/\kappa_i$ cancels the drift
$a^\dagger(V-\kappa_iK)a$. With $\dd B_i=b_i\,\dd t$, the remaining terms are
\begin{equation}
h_T-Y=-\frac1{\sqrt{\kappa_i}}\int_0^T\bigl(a^\dagger V\,\dd B_i+\dd B_i^\dagger\,Va\bigr)-\frac1{\kappa_i}\int_0^Tb_i^\dagger V\,b_i\,\dd t .
\label{eq:Sinternalvacuum}
\end{equation}
Since the last integral in Eq.~\eqref{eq:Sinternalvacuum} annihilates the
vacuum, only the first contributes to the variance. The incoming vacuum
increment is independent of $a(t)$ and of earlier inputs, with its only
nonzero second moment given by $\langle\dd B_i\,\dd B_i^\dagger\rangle=
\openone\,\dd t$~\cite{Gardiner1985,GardinerZoller}. The variances of
successive increments therefore add, giving $T\langle a^\dagger V^2a\rangle/
\kappa_i$ in a stationary state. For the Gaussian state of
Sec.~\ref{sec:generator}, $\langle a^\dagger V^2a\rangle=\VarG-2v^\dagger
Pv-\tr(PVPV)$. We thus obtain
\begin{equation}
\dot F\le\frac{4\langle a^\dagger V^2a\rangle}{\kappa_i}\le\frac{4\,\VarG}{\kappa_i} .
\label{eq:Sfullhigh}
\end{equation}

The second inequality uses the phase-preserving model with a coherent probe.
For $\kappa_i\geq\delta$, it gives Eq.~(4) of the Letter for the full QFI with
$\VarG$ replacing $\VarGa$. The first inequality is more general. It requires
independent vacuum inputs at the internal loss ports and holds with a time
average for nonstationary states. It therefore also applies to squeezed or
entangled probes and to parametrically pumped modes. For $\lVert
V\rVert\leq1$, the rate is at most $4/\kappa_i$ times the mean stored photon
number, including squeezed photons, regardless of the poles. For a single
cavity this recovers the frequency-estimation bound of
Ref.~\cite{Gorecki2025}.

\textit{A bound that also uses the dynamics.}---For $0<\kappa_i<\delta$, a
tighter bound requires incorporating the resonator dynamics. Since a coherent
drive leaves the covariance unchanged, we can evaluate $\dot F_{\rm cov}$
with the probe off. We measure rates in units of $\delta$, with
$r=\kappa_i/\delta$. To exploit these dynamics, we introduce a quadratic
resonator observable $a^\dagger Xa$, whose change over the measurement
interval can be added to the accumulated generator without affecting its
long-time variance rate. For Hermitian $X$, define $\mathcal LX=A^\dagger X+XA$
and set
\begin{equation}
K=\frac1r(V+\mathcal LX),\qquad Z_T=h_T-Y+(a^\dagger Xa)(T)-(a^\dagger Xa)(0).
\end{equation}
This is possible because the endpoint terms have bounded variance in the
stationary state. To compute
the variance rate of $Z_T$, we use the It\^o product rule for
$\dd(a^\dagger Xa)$, including the contribution $\dd a^\dagger X\,\dd a$
from the input fluctuations. For vacuum inputs, $\dd B\,\dd B^\dagger=\openone\,\dd
t$, while $\dd B^\dagger\dd B$ and $\dd B\,\dd B$ vanish.
Equation~\eqref{eq:Slangevin} gives
\begin{equation}
\begin{aligned}
\dd(a^\dagger Xa)&=\bigl[a^\dagger(\mathcal LX)a+\tr(K_GX)\bigr]\dd t
-\bigl[a^\dagger XC_L^\dagger\dd B_L+\sqrt r\,a^\dagger X\,\dd B_i-a^\dagger XC_G^\dagger\dd B_G^\dagger+\mathrm{h.c.}\bigr],\\
\dd Y&=r\,a^\dagger Ka\,\dd t+\sqrt r\,\bigl[a^\dagger K\,\dd B_i+\mathrm{h.c.}\bigr]+b_i^\dagger K\,b_i\,\dd t ,
\end{aligned}
\end{equation}
so the operator part of the drift cancels by $V-rK+\mathcal LX=0$. The
remaining scalar drift has no variance.

Increments at different times are uncorrelated. Internal loss contributes
through $K+X$, while external loss and gain contribute through $X$. The gain
term involves $\openone+P$ because a gain port creates a photon. The variance
rate is therefore
\[
r\tr[P(K+X)^2]+\tr(PXK_LX)+\tr[(\openone+P)XK_GX].
\]
To simplify it, use Eq.~\eqref{eq:SP} and the drift identity to write
\begin{equation}
-2\,\mathrm{Re}\tr(PX\,\mathcal LX)=\tr[PX(K_L-K_G+r)X]+\tr(K_GX^2),
\label{eq:SBident}
\end{equation}
Substituting for $K$ now gives, for every Hermitian $X$,
\begin{equation}
\frac{\dot F_{\rm cov}}4\le D(X)=\frac1r\tr\bigl[P(V+\mathcal LX)^2\bigr]+2\,\mathrm{Re}\tr(PXV)+2\tr(PXK_GX).
\label{eq:Sgauge}
\end{equation}

\subsection{Two-mode networks and active exceptional points}
\label{sec:classes}

To apply the displacement bound of Sec.~\ref{sec:active}, we recast the
minimization of $D(X)$ as a displacement problem for an effective network.
The relevant variables are the photon populations and intermode coherences
$a_j^\dagger a_k$ entering $\hat G_2$. Their homogeneous evolution is governed
by the linear map $\mathcal L$, with decay rates given by sums of two mode
decay rates.

Treat Hermitian matrices as vectors with the real inner product
$(X,X')=\mathrm{Re}\tr(PXX')$, identifying matrices of zero norm with zero.
This identification also works for singular $P$. Indeed, the integral
representation of $P$ in Sec.~\ref{sec:generator} shows that its range is
invariant under $A$ and contains the range of $K_G$. If $(X,X)=0$, then $X$
vanishes on the range of $P$, and so does $\mathcal LX$. The following
quadratic forms are therefore well defined on this space.

Let $A_2$ be the adjoint of $\mathcal L$ in this inner product. Define three
positive operators by
\begin{equation}
2(X,P_2X)=\tr(PXPX),\qquad(X,K_{G,2}X)=\tr(PXK_GX),\qquad(X,K_{L,2}X)=\tr(PXK_LX)+\tr(K_GX^2).
\end{equation}
Using Eqs.~\eqref{eq:SP} and \eqref{eq:SBident} in these forms gives
\begin{equation}
A_2P_2+P_2A_2^\dagger=-K_{G,2},\qquad A_2+A_2^\dagger=-K_{L,2}+K_{G,2}-r\openone ,
\end{equation}
and $\VarGb=(V,(\openone+2P_2)V)$. These are the noise and drift identities of
an effective network in which $V$ plays the role of $v$. Its poles belong to
the set $\bar\lambda_j+\lambda_k$ and decay at rates of at least $2$. Its
internal loss rate is still $r$.

Since $\mathcal L=A_2^\dagger$, we can write Eq.~\eqref{eq:Sgauge} as
\begin{equation}
r\,D(X)=(V,V)+2(X,(A_2+r)V)+(X,(A_2A_2^\dagger+2rK_{G,2})X) ,
\end{equation}
and complete the square to obtain
\begin{equation}
\min_XD(X)=\frac1r(V,(\openone-M_2)V),\qquad M_2=(A_2^\dagger+r)(A_2A_2^\dagger+2rK_{G,2})^{-1}(A_2+r),
\end{equation}
This has the same form as Eq.~\eqref{eq:SM}. Extending the real operators to a
complex space leaves the minimum unchanged, so Eq.~\eqref{eq:Sgainineq}
applies.

To obtain a bound that depends on the number of independent directions
generated by the signal, we restrict $X$ to the span of
$V,\mathcal LV,\mathcal L^2V,\ldots$, and denote its dimension by $d$.
Since this restriction can only raise the minimum of $D(X)$, the resulting
expression remains an upper bound on the covariance QFI. If $\Pi$ is the
orthogonal projection onto this span, invariance under $A_2^\dagger$ gives
$\Pi A_2=\Pi A_2\Pi$. Thus compressing the operators to the span preserves the
drift and noise identities as well as the pole floor. Dividing the effective
rates by two to set the floor to unity gives
\begin{equation}
\frac{\dot F_{\rm cov}}{4\,\VarGb}\le\frac{1-(1-r/2)^{2d}}r ,
\label{eq:Scov}
\end{equation}

For the covariance term to obey the displacement bound, it suffices that
$(1-r/2)^d\geq(1-r)^n$. Since $(1-r/2)^2>1-r$, this holds strictly for
$d\leq2n$. Two important cases follow.

\textit{Two modes.}---The space of Hermitian matrices has real dimension
$n^2$. For $n=2$, this gives $d\leq4=2n$ for any pole positions.

\textit{A full-order exceptional point.}---At an EP$_n$, write
$A=\lambda\openone+N$ with $N^n=0$. The maps $X\mapsto N^\dagger X$ and
$X\mapsto XN$ commute. Every term in the $(2n-1)$st power of their sum
contains at least $n$ factors of one of the maps and vanishes. Hence
$d\leq2n-1$.

In both cases the full QFI obeys Eq.~(4) of the Letter with $\VarG$ in place
of $\VarGa$. For $0<\kappa_i<\delta$ and nonzero generator variance, the
inequality is strict whenever gain is present.

\subsection{Weak internal loss}
\label{sec:lowloss}

For $n\geq3$ with split poles, $d$ can exceed $2n$. In the weak-loss limit
$r\to0$, the right-hand side of Eq.~\eqref{eq:Scov} approaches $d$, whereas
the displacement bound approaches $2n$. To establish the bound when $d>2n$,
we therefore exploit the frequency dependence of the fluctuations.

\textit{Information in the joint pure state.}---Let $X_0$ solve $\mathcal
LX_0=-V$. This choice sets $K=0$, so $D(X_0)$ is the variance rate of $h_T$
with the probe off. Stationarity gives
$D(X_0)=\int_{-\infty}^\infty\langle\Delta\hat G_2(t)\,\Delta\hat
G_2(0)\rangle\,\dd t$, where $\Delta\hat G_2=\hat G_2-\langle\hat G_2\rangle$.
Applying Wick's theorem to the Gaussian fluctuations and integrating over
time, we obtain the joint pure-state QFI rate $\dot F_{\rm cov}^{\rm all}=4D(X_0)$
as the spectral overlap
\begin{equation}
\dot F^{\rm all}_{\rm cov}=4\int\tr\bigl[V\Sigma_+(\omega)V\Sigma_-(\omega)\bigr]\frac{\dd\omega}{2\pi},\qquad
\Sigma_+=\chi(K_L+r\openone)\chi^\dagger,\qquad\Sigma_-=\chi K_G\chi^\dagger .
\label{eq:Scovall}
\end{equation}
This rate bounds the information available in the monitored fields.

The spectra $\Sigma_+$ and $\Sigma_-$ integrate to $\openone+P$ and $P$,
respectively, with measure $\dd\omega/(2\pi)$. Equation~\eqref{eq:Sspec} gives
the pointwise bounds $\Sigma_+\preceq\ell(\openone+P)$ and
$\Sigma_-\preceq\ell P$. For $\VarGb>0$, define
$w(\omega)=\tr[V(\openone+P)V\Sigma_-]/\VarGb$. Then $0\leq w\leq\ell$ and
$\int w\,\dd\omega/(2\pi)=1$. The trace in Eq.~\eqref{eq:Scovall} is at most
$\ell w\VarGb$.

\textit{Bounding the spectral overlap.}---The largest overlap allowed by these
constraints occurs when all poles coincide at the floor and $w$ occupies the
peak of $\ell$. To prove the bound, set $\ell_0(\omega)=2n/(1+\omega^2)$. For
any $m>0$, $\ell w\leq mw+h_m(\ell)$, where $h_m(x)=x\max(0,x-m)$ is convex
and $h_m(0)=0$.

By Eq.~\eqref{eq:Strace}, $\ell$ is the average of the $n$ functions
$n\ell_k$, with $\ell_k=2\delta_k/[\delta_k^2+(\omega+\nu_k)^2]$. Convexity
gives $h_m(\ell)\leq n^{-1}\sum_k h_m(n\ell_k)$. Changing variables to
$\omega=\delta_kx-\nu_k$ in each integral gives
\[
\int h_m(n\ell_k)\,\dd\omega=\int\delta_k h_m(\ell_0(x)/\delta_k)\,\dd
x\leq\int h_m(\ell_0(x))\,\dd x,
\]
where the inequality follows from $\delta_k\geq1$. Choose $m=\ell_0(\omega_*)$
so that $\int_{-\omega_*}^{\omega_*}\ell_0\,\dd\omega=2\pi$. The terms
proportional to $m$ cancel, leaving
\begin{equation}
\int\ell w\,\frac{\dd\omega}{2\pi}\le m+\int h_m(\ell_0)\,\frac{\dd\omega}{2\pi}=\int_{-\omega_*}^{\omega_*}\ell_0^2\,\frac{\dd\omega}{2\pi}
=n\Bigl[1+\frac n\pi\sin\frac\pi n\Bigr]\equiv c_n ,\qquad\omega_*=\tan\frac\pi{2n} .
\label{eq:Scn}
\end{equation}
Thus $D(X_0)\leq c_n\VarGb$.

\textit{Combining the two bounds.}---The choice $X=0$ recovers the
internal-loss bound, while $X=X_0$ gives the bound obtained from the
fluctuation spectra. To combine their respective constraints, we interpolate
between these choices by setting $X=sX_0$, with $0\leq s\leq1$.
Equation~\eqref{eq:Sgauge} gives
\[
D(sX_0)=\frac{(1-s)^2}{r}\tr(PV^2)+2s\,\mathrm{Re}\tr(PX_0V)+2s^2\tr(PX_0K_GX_0).
\]
Using $s^2\leq s$, $\tr(PV^2)\leq\VarGb$, and the bound on $D(X_0)$ yields
\begin{equation}
D(s\,X_0)\le\Bigl[\frac{(1-s)^2}r+s\,c_n\Bigr]\VarGb ,\qquad0\le s\le1,
\end{equation}
and for $r\leq2/c_n$ the minimizing choice $1-s=rc_n/2$ gives
\begin{equation}
\frac{\dot F_{\rm cov}}{4\,\VarGb}\le c_n-\frac{rc_n^2}4 .
\label{eq:Sweak}
\end{equation}

Since $c_n<2n$, this bound lies below $[1-(1-r)^{2n}]/r$ for sufficiently
small $r$. The first crossing $r_*(n)$ of the two expressions sets the range
of this proof. It occurs at $r_*\simeq0.089$ for $n=3$ and $0.034$ for $n=4$,
with $r_*\sim\pi^2/(6n^3)$ for large $n$.

For $r_*(n)<r<1$, we return to Eq.~\eqref{eq:Scov}. Using $d\leq n^2$, we
recover the displacement bound whenever $(1-r/2)^n\geq1-r$, while
Eq.~\eqref{eq:Sfullhigh} covers $r\geq1$. These arguments leave part of the
intermediate-loss regime unresolved for networks with $n\geq3$ and split
poles. Although a numerical search for $n=3$ and $4$ found no violation in
this interval, the general bound remains unproven there.

\section{Uniform signals, static errors, and settling time}
\label{sec:profile}

The optimum in Sec.~\ref{sec:design} assumes a matched signal and a constraint
on the poles of the nominal network. Here we examine how the comparison
changes when the signal is uniform, when the pole floor must survive
fabrication errors, or when the sensors must settle in the same time.

\subsection{Uniform frequency shift and pole splitting}
\label{sec:profiles}

For a uniform shift, $V=\openone$, the response depends on the overlap of the
driven and time-reversed fields. In the cascade of
Sec.~\ref{sec:realizations}, these fields have components proportional to
$(-\rho)^{k-1}$ and $(-\rho)^{n-k}$. Their overlap is proportional to
$n(-\rho)^{n-1}$, while each squared norm contains the sum $R_n$. For a probe
in the coupled channel this gives
\begin{equation}
\frac{G_{\rm uni}}{G_1^\star}=\frac{n^2\rho^{2(n-1)}}{R_n} .
\label{eq:Suni}
\end{equation}
The uniform shift is invariant under the change of basis from the cascade to
the chain, so the same result holds for the chain driven through its end port.
The ratio falls below unity at $\kappa_i/\delta\simeq0.42$ for $n=2$ and
$0.24$ for $n=6$. On the same chain, the alternating shift aligns the
contributions from the resonators and gives $G_{\rm alt}=R_nG_1^\star$. For
$\kappa_i<\delta$, the ratio is
$G_{\rm alt}/G_{\rm uni}=R_n^2/[n^2\rho^{2(n-1)}]$.
At $\kappa_i=\delta$, the uniform response vanishes for $n\geq2$.

To separate the effect of the signal profile from that of pole splitting,
consider two resonators with $\kappa_i=1/2$ in units of $\delta$. Increase the
coupling to $J=[(3/4)^2+\Delta^2]^{1/2}$ while keeping the port loading fixed.
The poles move to $-1\pm i\Delta$, and the end port drives
$\psi\propto(1/4,-iJ)^{\rm T}$. The two shifts give
\begin{equation}
\frac{G_{\rm alt}}{G_1^\star}=\frac{2(5/8+\Delta^2)}{(1+\Delta^2)^2},\qquad
\frac{G_{\rm alt}}{G_{\rm uni}}=\Bigl(\frac{1/16+J^2}{1/16-J^2}\Bigr)^2 ,
\label{eq:Ssplit}
\end{equation}
as plotted in Fig.~3(b) of the Letter. At the EP, the alternating and uniform
shifts give $1.25$ and $0.80$ times the single-cavity optimum, respectively.
Since the alternating shift remains matched for every $\Delta$, the decrease
in its information isolates the effect of pole splitting and is quadratic in
$\Delta$ near the EP.

\subsection{Cost of guaranteeing the pole floor under static errors}
\label{sec:robust}

The quadratic dependence in Eq.~\eqref{eq:Ssplit} suggests that a small
frequency splitting may reduce the cost of maintaining the pole floor under
fabrication errors. To examine this possibility, we consider passive networks
with fixed $n\geq2$ and $0<r=\kappa_i/\delta<1$, and measure rates in units of
$\delta$. We require every pole to satisfy the floor for every static error
$H\mapsto H+\mathcal E$, with $\mathcal E$ Hermitian and
$\lVert\mathcal E\rVert\leq\varepsilon$. These perturbations may affect any
detuning or coupling while leaving the port loading and internal loss
unchanged.

Write the nominal poles as $\lambda_k=-(1+\mu_k)+ix_k$, with decay margins
$\mu_k\geq0$. We measure the cost of the guarantee by the shortfall
$\zeta=1-G/G_n^\star$ of the \emph{error-free} network, with the best signal
profile and all external ports monitored.

\textit{Cost of moving the poles.}---Set $f_k=|1-r/(1+\mu_k-ix_k)|^2$. The
pole-dependent bound in Eq.~\eqref{eq:Sbound} gives
\begin{equation}
\zeta\ge\frac{\prod_kf_k-\rho^{2n}}{1-\rho^{2n}},\qquad
f_k-\rho^2=\frac{r[2\rho\mu_k+(2-r)(\mu_k^2+x_k^2)]}{(1+\mu_k)^2+x_k^2},
\label{eq:Szeta}
\end{equation}
with equality for a single external channel and a matched signal. A small
decay margin costs information to first order, while a frequency offset enters
only to second order. To capture both contributions, we define
\begin{equation}
\Omega=\sum_k(\mu_k+x_k^2).
\end{equation}
For small pole displacements, Eq.~\eqref{eq:Szeta} bounds $\zeta$ below by a
positive constant times $\Omega$ and, for a matched single-channel network,
also above by a constant times $\Omega$, with both constants depending only
on $n$ and $r$. If any margin or
absolute detuning exceeds unity, Eq.~\eqref{eq:Szeta} gives a positive lower
bound independent of $\varepsilon$.

\textit{Keeping the nominal poles at an EP.}---Let $A=\lambda\openone+N$ at an
EP$_n$ and write $N^{n-1}=\sigma\hat x\hat y^\dagger$ with unit vectors $\hat
x,\hat y$. Expanding the characteristic polynomial about $\lambda$ gives
\begin{equation}
(\Delta\lambda)^n=-i\tr(N^{n-1}\mathcal E)+O(\varepsilon^{1+1/n}).
\label{eq:Sxi}
\end{equation}
Since $N$ is nilpotent, $\hat y^\dagger\hat x=0$. The Hermitian error
$\mathcal E=i\varepsilon(\hat y\hat x^\dagger-\hat x\hat y^\dagger)$ has norm
$\varepsilon$ and makes the leading term $\sigma\varepsilon$. By Rouch\'e's
theorem, one pole then moves toward the imaginary axis by
$(\sigma\varepsilon)^{1/n}+O(\varepsilon^{2/n})$. No admissible error gives a
larger leading displacement, since $|\tr(N^{n-1}\mathcal
E)|\leq\sigma\varepsilon$. The required margin and the corresponding cost for
the optimal EP design are
\begin{equation}
\mu=(\sigma\varepsilon)^{1/n}\bigl[1+O(\varepsilon^{1/n})\bigr],\qquad
\zeta\simeq\frac{2nr\rho^{2n-1}}{1-\rho^{2n}}\,\bigl[(2-r)^{n-1}\varepsilon\bigr]^{1/n},
\label{eq:SEPkept}
\end{equation}
where the cost uses $\sigma=(2-r)^{n-1}$ at the optimum. The exponent $1/n$
comes from the eigenvalue splitting at the EP~\cite{Burke2003}.

\textit{Splitting the nominal poles.}---Since frequency offsets cost
information quadratically, a small splitting can be advantageous if it reduces
the required decay margin. We choose the cascade of Eq.~\eqref{eq:Scascade}
with nominal poles $-(1+\mu)+ix_k$, where $\mu$ is a common decay margin. To
realize this margin, we replace $\delta_0$ in the cascade couplings and port
loading by $1+\mu-r/2$, keeping the resulting loading fixed under perturbations.
We choose $x_k=\varepsilon_{\rm s}\alpha_k$, where the $\alpha_k$ are distinct
fixed numbers of order unity. The spectral projectors have norms of order
$\varepsilon_{\rm s}^{1-n}$. The Bauer--Fike bound~\cite{BauerFike1960}
therefore limits each pole displacement to a constant times
$\varepsilon\varepsilon_{\rm s}^{1-n}$, so a decay margin of this order
guarantees the floor. Balancing the linear cost of this margin against the
quadratic cost of the frequency offsets gives
$\varepsilon_{\rm s}=\varepsilon^{1/(n+1)}$, and hence
\begin{equation}
\zeta=\Theta(\varepsilon_{\rm s}^2)
=\Theta\!\left(\varepsilon^{2/(n+1)}\right),
\label{eq:Ssplitlaw}
\end{equation}
which is smaller than the cost of keeping the EP for sufficiently small
$\varepsilon$.

\textit{Lower bound for any passive design.}---We show that no passive network
can improve the exponent in Eq.~\eqref{eq:Ssplitlaw}. Since the shortfall of
the split cascade vanishes as $\varepsilon\to0$, only networks with small
$\zeta$ can improve upon it. For such networks, Eq.~\eqref{eq:Szeta} ensures
that all $\mu_k$ and
$|x_k|$ are at most one and that $\Omega$ is bounded by a constant times
$\zeta$.

These restrictions give a compact set of admissible drifts. Indeed, passivity
makes $-(A+A^\dagger)$ positive semidefinite with bounded trace, so its
squared trace norm bounds $\tr[(A+A^\dagger)^2]$. The identity $\lVert
A\rVert_{\rm F}^2=\tfrac12\tr[(A+A^\dagger)^2]-\sum_k\mathrm{Re}(\lambda_k^2)$
then bounds the drift norm. The pole and passivity constraints are closed. On
this set the optimized shortfall is continuous and vanishes only on the
unitary orbit of the optimal EP$_n$. A continuous, unitarily invariant
function of $A$ must therefore approach its value on that orbit as
$\zeta\to0$.

Let $\bar x=n^{-1}\sum_k x_k$ and define the centered matrix
\begin{equation}
B=-i(A+\openone)-\bar x\openone ,
\end{equation}
At the optimal EP$_n$, the Hermitian matrix
$D=[B^{n-1}-(B^{n-1})^\dagger]/(2i)$ has trace norm $\sigma=(2-r)^{n-1}$. By
continuity, $\lVert D\rVert_1\geq\sigma/2$ for sufficiently small $\zeta$.
Applied to $\lVert N^{n-1}\rVert$ on the set of EPs, the same argument shows
that every near-optimal EP$_n$ incurs a cost of at least order
$\varepsilon^{1/n}$.

The floor constrains the imaginary part of $\tr(B-\mathcal E)^n$. To see how,
write the eigenvalues of $B-\mathcal E$ as $a_j+ib_j$. The guarantee requires
$b_j\geq0$ for every admissible error. Since $\tr\mathcal E$ is real, the
first two moments give
\begin{equation}
\sum_jb_j=\sum_k\mu_k,\qquad
\sum_j(a_j^2-b_j^2)=\mathrm{Re}\tr(B-\mathcal E)^2\le\sum_k(x_k-\bar x)^2+O(\varepsilon).
\end{equation}
It follows that $\sum_j b_j^2\leq(\sum_k\mu_k)^2$. Adding twice this bound to
the second moment bounds $\sum_j|a_j+ib_j|^2$. Using $|\mathrm{Im}(w^n)|\leq
n|\mathrm{Im}\,w||w|^{n-1}$ gives
\begin{equation}
\bigl|\mathrm{Im}\tr(B-\mathcal E)^n\bigr|\le n\Bigl(\sum_k\mu_k\Bigr)\Bigl[\sum_k(x_k-\bar x)^2+2\Bigl(\sum_k\mu_k\Bigr)^2+O(\varepsilon)\Bigr]^{(n-1)/2} .
\label{eq:Smoment}
\end{equation}

An allowed error can change this moment at first order. The linear term in
$\tr(B-\mathcal E)^n-\tr B^n$ is $-n\tr(B^{n-1}\mathcal E)$. For $\mathcal
E=\varepsilon\,\mathrm{sgn}(D)$, its imaginary part has magnitude
$n\varepsilon\lVert D\rVert_1\geq n\sigma\varepsilon/2$. The remainder is
uniformly $O(\varepsilon^2)$ because the drifts are bounded. Applying
Eq.~\eqref{eq:Smoment} with and without this error therefore gives, for some
$c'>0$,
\begin{equation}
c'\varepsilon\le\Bigl(\sum_k\mu_k\Bigr)\Bigl[\sum_k(x_k-\bar x)^2+2\Bigl(\sum_k\mu_k\Bigr)^2+O(\varepsilon)\Bigr]^{(n-1)/2} .
\label{eq:Skey}
\end{equation}

The right-hand side is at most of order
$\Omega[\max(\Omega,\varepsilon)]^{(n-1)/2}$. If $\Omega<\varepsilon$, this
would be $O(\varepsilon^{(n+1)/2})$, too small for Eq.~\eqref{eq:Skey} as
$\varepsilon\to0$. Hence $\Omega^{(n+1)/2}$ is at least of order
$\varepsilon$. The nominal shortfall is therefore at least of order
$\varepsilon^{2/(n+1)}$, as achieved by the split cascade.

Equation~\eqref{eq:Skey} also fixes the scales required to attain this order.
The total margin $\sum_k\mu_k$ must be of order $\varepsilon^{2/(n+1)}$ and
the frequency spread $[\sum_k(x_k-\bar x)^2]^{1/2}$ of order
$\varepsilon^{1/(n+1)}$. These conditions allow different arrangements of the
split poles.

\begin{figure}[t]
\centering
\includegraphics{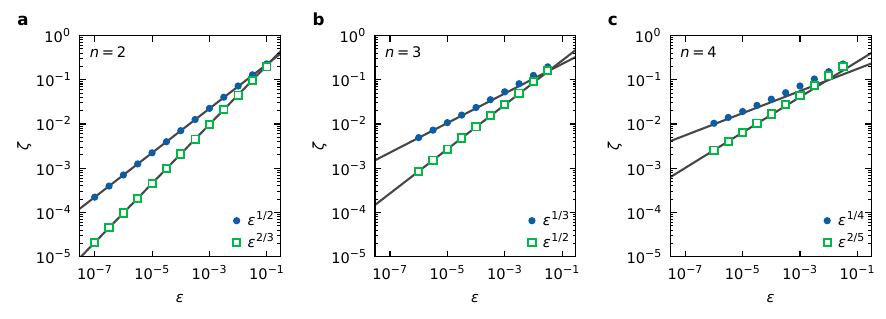}
\caption{Nominal information shortfall $\zeta$ required to maintain the pole floor
under static errors of norm at most $\varepsilon$, for $\kappa_i/\delta=0.3$
and (a) $n=2$, (b) $n=3$, and (c) $n=4$. Blue filled circles show an EP$_n$
with a decay margin. Green open squares show the best single-channel designs
found with split poles. Lines give Eq.~\eqref{eq:SEPkept} for the EP and
Eq.~\eqref{eq:Stwomode} for split poles in (a). In (b) and (c), the split-pole
lines use the exponent in Eq.~\eqref{eq:Ssplitlaw} and pass through the
leftmost point. The worst error is known exactly for two modes. For three and
four modes, the search used symmetric detunings and the largest adverse pole
shift found numerically.}
\label{fig:robust}
\end{figure}

\textit{Two resonators.}---For poles at $-(1+\mu)\pm i\varepsilon_{\rm s}$,
the worst error can be found explicitly. To leading order the floor requires
$2\mu\varepsilon_{\rm s}\geq(2-r)\varepsilon$. Minimizing the cost under this
constraint gives
\begin{equation}
\varepsilon_{\rm s}=\Bigl(\frac{\rho\varepsilon}2\Bigr)^{1/3},\qquad\mu=\frac{(2-r)\varepsilon}{2\varepsilon_{\rm s}},\qquad
\zeta=\frac{6r(2-r)\rho^2}{1-\rho^4}\Bigl(\frac{\rho\varepsilon}2\Bigr)^{2/3} .
\label{eq:Stwomode}
\end{equation}
Figure~\ref{fig:robust} compares the predicted scaling with numerical results
for two to four modes. Splitting the poles gives a modest improvement at
percent-level errors. The relative improvement grows as the allowed error
decreases.

\subsection{Settling time}
\label{sec:settling}

Although the pole floor places a lower bound on the asymptotic decay rates,
the time required to reach a given residual energy also depends on the
transient response. After the probe is switched off, the field evolves as
$e^{At}\psi$. In a passive network, an eigenmode decoupled from all external
ports would decay at rate $\kappa_i/2$, which is excluded when
$\delta>\kappa_i/2$. The slowest excited pole therefore sets the exponential
envelope of the emitted power, with twice the amplitude decay rate. At an EP,
however, polynomial factors in $t$ can delay settling even when the
asymptotic decay rate is unchanged.

Compare a lossless EP$_n$ with a single cavity that reaches the same residual
energy fraction $\varepsilon_T$ in the same time. A cavity of amplitude decay
rate $\delta_1$ settles in $T=\ln(1/\varepsilon_T)/(2\delta_1)$ and gives
$\dot F/\VarGa=8/\delta_1$. The matched EP$_n$ gives $8n/\delta$ and settles
in time $T_n$. Setting $T=T_n$ gives the advantage
\begin{equation}
G_T=\frac{n\ln(1/\varepsilon_T)}{2\delta T_n} .
\label{eq:SGT}
\end{equation}

\begin{figure}[t]
\centering
\includegraphics{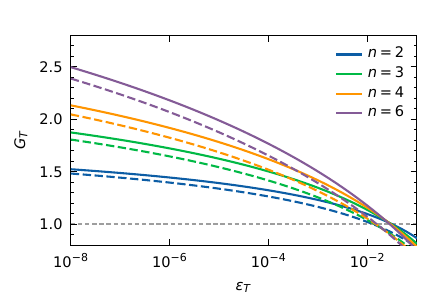}
\caption{Advantage $G_T$ of a lossless EP$_n$ over a single cavity at equal settling
time as a function of the residual energy fraction $\varepsilon_T$. Solid
curves use the remaining impulse-response energy of the matched readout.
Dashed curves use the largest remaining energy fraction over all initial
fields. The gray line marks equal performance.}
\label{fig:delay}
\end{figure}

We use two definitions of $T_n$. For the matched readout, $T_n$ is the time
after which a fraction $\varepsilon_T$ of the total impulse-response energy
remains to be emitted. In units with $\delta=1$, the impulse response of the
lossless cascade is proportional to $e^{-t}h_n(t)$, where
$h_n(t)=\sum_{jk}[e^{-2Nt}]_{jk}(-1)^{n-k}$ and $N$ has ones below the
diagonal and zeros elsewhere. We determine $T_n$ from
\[
\frac{\int_{T_n}^\infty e^{-2t}|h_n(t)|^2\,\dd t}{\int_0^\infty
e^{-2t}|h_n(t)|^2\,\dd t}=\varepsilon_T.
\]
For the second criterion, every initial field must have lost the same fraction
of its energy or more. The largest remaining fraction is $\lVert
e^{AT_n}\rVert^2=\varepsilon_T$. At long times the amplitude norm behaves as
$\lVert e^{At}\rVert\sim e^{-t}(2t)^{n-1}/(n-1)!$ in these units. Restoring
$\delta$ gives
\begin{equation}
2\delta T_n\simeq\ln\frac1{\varepsilon_T}+2(n-1)\ln\ln\frac1{\varepsilon_T}.
\label{eq:SRing}
\end{equation}
The advantage approaches $n$ only logarithmically as $\varepsilon_T\to0$.
Figure~\ref{fig:delay} shows that for $\varepsilon_T=10^{-2}$ or $10^{-3}$ the
advantage is about $1.0$--$1.5$ for the orders shown.

At fixed settling time, a network with split poles can outperform the EP. A
lossless cascade with poles $-\delta_k+i\nu_k$ and a matched signal gives
$\dot F/\VarGa=8\sum_k\delta_k/(\delta_k^2+\nu_k^2)$. Relative to a cavity
with the same settling time $T$, this gives
\begin{equation}
G_T=\frac{\ln(1/\varepsilon_T)}{2T}\sum_{k=1}^n\frac{\delta_k}{\delta_k^2+\nu_k^2} ,
\label{eq:SGTsplit}
\end{equation}
which reduces to Eq.~\eqref{eq:SGT} for coincident resonant poles. Frequency
splitting reduces the sum but can also shorten $T$ by suppressing the
polynomial transient.

For example, take three modes with decay rate $\delta$ and detunings
$0,\pm\nu$. Under the worst-case initial-field criterion with
$\varepsilon_T=10^{-2}$, the EP$_3$ gives $G_T=1.04$. The split cascade
exceeds this value for $\nu$ between about $\delta$ and $2.7\delta$, reaching
$1.24$ near the upper end. For a slightly larger splitting, the residual
energy stays just above the threshold for an extended interval, delaying the
threshold crossing and reducing $G_T$ below unity. Thus, an EP that attains
the optimum at a fixed pole floor can be outperformed by a network with
split poles at equal settling time.

\subsection{A local shift in two rings and directional amplification in a lattice}
\label{sec:reconcile}

\textit{A local shift in two rings.}---For two coupled rings at an EP$_2$, a
comparison at equal decay rates found that the advantage per incident photon
disappears above $\kappa_c=(\sqrt2-1)\gamma/2$, where $\gamma$ is the
waveguide coupling rate~\cite{Wiersig2026}. This device is the chain of
Eq.~\eqref{eq:Schain} with $n=2$, $\kappa_e=\gamma$, and
$\delta=\gamma/4+\kappa_i/2$. The signal shifts only the ring farthest from
the port, so $V=\mathrm{diag}(0,1)$.

The information per incident photon is $4\kappa_e^2|\chi_{12}|^4$, with
$\chi_{12}=-i\delta_0/\delta^2$ and $\delta_0=\delta-\kappa_i/2$. For
$\kappa_i\leq\delta$, the best reference cavity operates at the same decay
rate $\delta$, giving
\begin{equation}
\frac{(\dot F/\Phi)_{n=2}}{(\dot F/\Phi)_{n=1}}=4\Bigl(1-\frac{\kappa_i}{2\delta}\Bigr)^4 .
\label{eq:Skc}
\end{equation}
The ratio equals one at $\kappa_i/\delta=2-\sqrt2$, precisely
$\kappa_i=\kappa_c$. For the alternating shift the ratio is
$R_2^2=(1+\rho^2)^2>1$ throughout $\kappa_i<\delta$. The earlier threshold
therefore depends on where the signal acts.

At fixed stored photon number, the local shift performs particularly well at
weak loss. On resonance, $|\psi_1/\psi_2|=\kappa_i/(2\delta_0)$, so nearly all
photons then occupy the ring that senses the shift. With
$N=\lVert\psi\rVert^2$, the information per stored photon as a fraction of
$4/\kappa_i$ is
\begin{equation}
\frac{\kappa_i\dot F}{4N}=\frac{4\kappa_i\delta_0^5}{\delta^4(\delta_0^2+\kappa_i^2/4)} .
\label{eq:Sfar}
\end{equation}
For $0<\kappa_i/\delta\leq0.3$, this is more than $94\%$ of the optimum
$1-\rho^4$. It falls to the single-cavity value $1-\rho^2$ at
$\kappa_i/\delta\simeq0.51$. In longer chains, the stored photons are
distributed over more resonators, reducing the fraction that directly senses
a shift of the last resonator. Consequently, in the weak-loss limit, this
local shift retains about $79\%$ of the optimum for $n=3$ and $64\%$ for $n=4$.

\textit{Directional amplification in a lattice.}---We next consider a signal
confined to the last resonator of a parametrically coupled chain. Such
systems are predicted to exhibit an exponential increase in sensitivity per
photon with lattice length $L$~\cite{McDonald2020,Bao2022}. We ask whether
this enhancement persists when the information is normalized by the generator
variance. The hopping strength is $J_0$ and the pairing strength is
$\Delta_0<J_0$. The first resonator couples to a monitored port at rate
$\kappa$. The directional amplification of the two quadratures follows from
their bulk equations of motion,
$\dot x_j=(J_0+\Delta_0)x_{j-1}-(J_0-\Delta_0)x_{j+1}$, with $p_j$
obeying the same equation with $\Delta_0$ replaced by $-\Delta_0$, so that
the two quadratures are amplified in opposite directions.

To evaluate the information and generator variance, set
$\Lambda_0=[(J_0+\Delta_0)/(J_0-\Delta_0)]^{1/2}$. The squeezing
transformation $x_j=\Lambda_0^{j-1}\tilde x_j$, $p_j=\Lambda_0^{1-j}\tilde
p_j$ removes the pairing and gives a passive chain with hopping
$\sqrt{J_0^2-\Delta_0^2}$. Since the transformation leaves the first resonator
unchanged, the input fluctuations remain in vacuum, as do the fluctuations
about the coherent field in the transformed passive chain.

For a fixed local coherent amplitude along the amplified quadrature, the
linearized generator of the last-resonator detuning is proportional to
$\Lambda_0^{L-1}\delta\tilde x_L$. The displacement information and the
generator variance therefore acquire the same exponential factor
$\Lambda_0^{2(L-1)}$, which cancels in their ratio. The normalized information
consequently equals that of the transformed passive chain. For odd $L$, it
equals $\dot F_{\rm lin}/\VarGa=16/\kappa$, the value for a single cavity with
the same port coupling.

\section{Simulated homodyne measurements on superconducting resonator chains}
\label{sec:sims}

To determine whether the predicted difference between alternating and uniform
shifts remains observable in the presence of experimental imperfections, we
simulate the measurement proposed in the Letter for the chain of
Eq.~\eqref{eq:Schain}, with the drive and readout at one end. The flux-tunable
resonators operate at $6$~GHz, with $\delta/(2\pi)=1$~MHz. For
$\kappa_i/\delta=0.3$--$0.5$, the corresponding internal quality factors are
$(1.2$--$2)\times10^4$. Whereas Sec.~\ref{sec:robust} required the pole floor
to hold for every allowed Hamiltonian error, here we allow the decay rates to
vary from device to device and evaluate the average performance after tuning.

\subsection{Comparing two signal profiles on the same device}
\label{sec:device}

Using Eq.~\eqref{eq:Slangevin}, we generate homodyne records of the reflected
field and estimate $\theta$ with a Kalman filter based on the unperturbed
network. For a correctly specified linear Gaussian model, the long-record
estimator variance approaches the Cram\'er--Rao bound~\cite{Grenander1954}.
As a check on this procedure, we verify that the ideal-chain simulations
reproduce the predicted advantage $R_n$ for the alternating shift.

For the imperfect chains, we include $2\%$ relative errors in the couplings
and port loading, a $5\%$ spread in internal loss, and residual frequency
errors of $0.01\delta$ after tuning. We optimize the resonator frequencies for
the alternating shift in each realization, then test both shifts without
retuning. While the filter incorporates the calibrated static parameters, it
does not account for record-to-record fluctuations in flux bias, which
typically shift each resonance by $0.005\delta$. To include thermal noise and
imperfect readout, we assume a thermal occupation of $0.03$ in the input line
and loss baths and a detection efficiency of $0.5$.

We set the coherent drive so that $N_v=\lVert V\psi\rVert^2=10$. For both
unit-magnitude signal profiles, $N_v$ equals the coherent photon number and,
in the passive vacuum model, the generator variance $\VarGa$. In the
simulations, thermal fluctuations also contribute to the generator variance.
For a record of duration $T$ and an estimate $\hat\theta$, we compare the
inverse estimator variances using
$\delta_{\rm act}/[T\,\mathrm{Var}(\hat\theta)N_v]$, where $\delta_{\rm act}$
is the slowest amplitude decay rate of that device. The common factor $1/8$
in Eq.~(3) of the Letter is omitted because it cancels in the information
ratios.

\begin{figure}[t]
\centering
\includegraphics{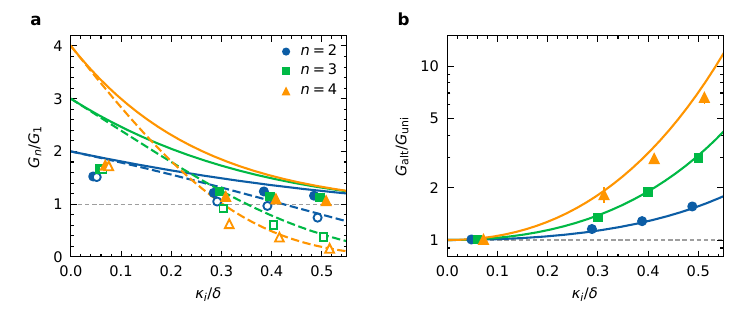}
\caption{Simulated homodyne information for $n=2$ (blue circles), $3$ (green squares),
and $4$ (orange triangles). (a) Mean normalized information relative to the
mean for imperfect single cavities, for alternating (filled) and uniform
(open) shifts. Solid and dashed lines give the ideal predictions $R_n$ and
Eq.~\eqref{eq:Suni}, respectively. (b) Ratio of the two means for the same
chains, with ideal predictions shown as lines. Each chain mean uses eight
simulated devices. Bars show one standard error in (a) and propagated
uncertainties neglecting covariance in (b). Points are offset for visibility.
Gray dashed lines mark unity.}
\label{fig:device}
\end{figure}

Figure~\ref{fig:device}(a) compares the mean normalized information for each
chain length with the mean for single resonators subject to the same
imperfections. For $n=2$--$4$ and $\kappa_i/\delta=0.3$--$0.5$, the alternating
shift gives $1.06$--$1.24$ times the single-cavity value. However, at $n=4$
and $\kappa_i/\delta=0.5$, the estimated advantage is only about $1.4$
standard errors above unity. The uniform shift performs worse than a single
cavity as the loss increases.

To isolate the effect of the signal profile, Fig.~\ref{fig:device}(b)
compares alternating and uniform shifts on the same set of devices. For four
modes at $\kappa_i/\delta=0.5$, the ratio of the alternating and uniform means
is $6.6\pm0.5$, compared with the ideal value $7.06$. The quoted
uncertainty uses first-order error propagation without the covariance between
the two means. The large ratio reflects the weak response to the uniform
shift. Although this comparison requires neither a reference cavity nor an
absolute photon-number calibration, it requires equal flux responsivities
because residual differences can modify the uniform response, and hence the
information ratio, at first order.

\subsection{Coupling disorder and Kerr nonlinearity}
\label{sec:kerr}

\begin{figure}[t]
\centering
\includegraphics[width=\linewidth]{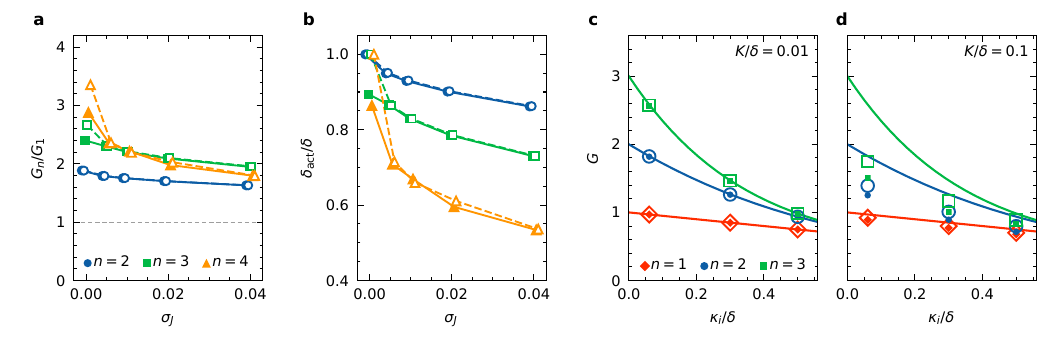}
\caption{Effects of disorder and Kerr nonlinearity. (a) Advantage and (b) actual pole
floor versus the relative error $\sigma_J$ in couplings and port loading at
$\kappa_i/\delta=0.06$, for $n=2$ (blue circles), $3$ (green squares), and $4$
(orange triangles). Open symbols and dashed lines include coupling and loading
errors alone. Filled symbols and solid lines also include loss and frequency
errors. Frequencies are optimized for each device, with flux fluctuations
omitted. Points average 16 realizations, except for the filled symbols at
$\sigma_J=0$ (one realization). Bars show one standard error where larger than
the symbols. Lines connect the offset points, and the gray dashed line marks
unity. (c), (d) Normalized homodyne information for the alternating shift at
$K/\delta=0.01$ and $0.1$, respectively, for $n=1$ (red diamonds), $2$ (blue
circles), and $3$ (green squares). Filled and open symbols show results before
and after compensation of the mean Kerr shift. Lines show the linear benchmark
from Eq.~\eqref{eq:Sbound}.}
\label{fig:limits}
\end{figure}

\textit{Coupling errors.}---We next examine how fabrication errors affect the
advantage gained by increasing the number of resonators. Errors in the
couplings and port loading split the poles and can move the slowest pole
toward the imaginary axis, lowering $\delta_{\rm act}$.
Figures~\ref{fig:limits}(a) and \ref{fig:limits}(b) illustrate this effect in
the weaker-loss regime $\kappa_i/\delta=0.06$, after optimizing the resonator
frequencies for each device.

For $n=4$, a $0.5\%$ error in couplings and loading alone reduces the mean
floor to $0.72\delta$ and the advantage from $3.35$ to $2.36$. The resulting
improvement over three resonators is small, and at $1\%$ disorder the two
means are indistinguishable within the reported uncertainties. The level of
disorder at which the additional resonator ceases to provide a discernible
advantage depends on the internal loss rate and the assumed errors.

\textit{Kerr nonlinearity.}---Photon accumulation near the far end of the
chain makes the response sensitive to the Kerr term $(K/2)\sum_k a_k^{\dagger
2}a_k^2$. To quantify this effect for the alternating shift, we set the
nominal coherent drive by $\lVert V\psi\rVert^2=1$ in the linear model and
solve the Lindblad master equation for up to three resonators. We evaluate
the homodyne information at the monitored port and normalize its rate as
$\delta\dot F_{\rm hom}/[8\VarG]$, using the full generator variance.
Figures~\ref{fig:limits}(c) and \ref{fig:limits}(d) compare the results before
and after retuning to compensate for the mean Kerr shift.

At $K=0.01\delta$, the reduction in information is below $1\%$, whereas at
$K=0.1\delta$ the reduction is larger and retuning recovers part of the loss.
Although all simulated values lie below the linear-network benchmark, its
derivation assumes linear dynamics and therefore does not establish a bound
for nonlinear networks.

At the chosen decay rate $\delta/(2\pi)=1$~MHz, the two simulated Kerr
strengths correspond to $K/(2\pi)=10$ and $100$~kHz, respectively. The larger
value is comparable to the Kerr shift per photon of a resonator tuned by a
single SQUID~\cite{Krantz2013}. The weaker nonlinearity considered in
Fig.~\ref{fig:limits}(c) can be approached by distributing the phase drop
across an array of $N_{\rm s}$ SQUIDs, which suppresses the Kerr shift
approximately as $1/N_{\rm s}^2$~\cite{Eichler2014}.

\end{bibunit}
\end{document}